\documentclass[a4paper,11pt]{article}
\usepackage{amsfonts}
\usepackage{amsmath}
\usepackage{amssymb}
\usepackage{graphicx}
\usepackage{array}
\usepackage{booktabs}
\usepackage{multirow}
\usepackage{makecell}
\usepackage{float}
\pdfoutput=1 

\usepackage{subcaption}
\usepackage{mymacros}
\usepackage{chngcntr}
\usepackage{verbatim}
\usepackage{amsthm}
\usepackage{graphics}
\usepackage{xcolor}
\usepackage{mathrsfs}
\usepackage{bbold}
\usepackage{cases}
\usepackage{epsfig}
\usepackage{epstopdf}
\usepackage{hyperref}
\usepackage{amsfonts}
\usepackage{hyperref}
\usepackage{jheppub} 

\usepackage[T1]{fontenc} 

\hypersetup{
	colorlinks=true,
	linkcolor=blue,
	filecolor=blue,
	urlcolor=blue,
	citecolor=blue,
}

\title{\boldmath Spin-dependent critical behavior of Lyapunov exponents in Reissner--Nordstr\"om--AdS black holes}

\author{Ranjie Luo\footnote{E-mail: luoranjie@hotmail.com},}
\author{Chuang Yang\footnote{E-mail: chuangyangyc@hotmail.com},}
\author{Deyou Chen\footnote{E-mail: deyouchen@hotmail.com}}

\affiliation{School of Science, Xihua University, Chengdu 610039, China}

\abstract{In this work, we investigate the small–large black hole phase transition of four-dimensional Reissner–Nordstr\"om–AdS black holes using the radial Lyapunov exponent of unstable circular orbits of spinning test particles. The radial instability rates in the two coexisting phases respond differently to the particle spin, giving rise to a spin-dependent difference while leaving the thermodynamic coexistence conditions unchanged. As the critical point is approached along the coexistence line, this difference inherits the square-root scaling of the horizon radius separation for all spins considered, but with a spin-dependent critical amplitude. We show analytically that this amplitude is determined by the derivative of the dimensionless Lyapunov exponent with respect to the dimensionless horizon radius at the critical point, while the spin derivative of this amplitude at zero spin determines the leading critical behaviour of the difference between the linear spin responses. The same horizon radius derivative also determines the finite, spin-dependent critical limit of the ratio between the instability-rate difference and the reduced latent heat. These results highlight the role of particle spin in shaping the dynamical critical amplitudes of black hole phase transitions.}

\begin{document} 
	\maketitle
	\flushbottom
	
\section{Introduction}

Thermodynamic phase transitions in anti-de Sitter (AdS) black holes date back to the Hawking--Page transition between thermal AdS and a Schwarzschild--AdS black hole \cite{HawkingPage1983}. An analogous first-order transition between the small black hole (SBH) and large black hole (LBH) phases was subsequently identified in charged AdS black holes \cite{Chamblin1999}. In the extended phase space, the negative cosmological constant is treated as a thermodynamic variable and identified with the positive thermodynamic pressure~\cite{KRT2009,Dolan2011}. For charged AdS black holes in the canonical ensemble, a first-order phase transition between the SBH and LBH phases occurs along a coexistence line in the pressure--temperature plane, which terminates at a critical point, closely analogous to the liquid--gas transition of a van der Waals fluid \cite{KM2012}. Reentrant phase transitions have also been found in various AdS black hole systems \cite{Altamirano2013,HBBM2015}, along with triple points at which three distinct phases coexist \cite{Altamirano2014,Frassino2014,WeiLiu2014,Cai2021}. More complex multicritical behaviour, including four-phase and five-phase coexistence points, has been identified in nonlinear electrodynamics, multiply rotating Kerr--AdS black holes, and Lovelock gravity \cite{Tavakoli2022,WuMann2023,WuMannLovelock2023}. In addition, hairy Lovelock black holes can exhibit a line of continuous phase transitions \cite{HMT2017}. Thermodynamic geometry has also been employed to explore the possible microscopic interpretation of black hole phase structures \cite{WeiLiu2015,WeiLiuMann2019}. These studies demonstrate the rich phase structure of AdS black holes in the extended phase space \cite{CCLY2013,XCH2015,GWWY2022,Singh2020,ZHJL2019,ZLY2017,LML2021,DLZ2022}. At any point along the SBH--LBH coexistence line, the two phases have the same temperature, pressure and electric charge, but different horizon radii and hence different background geometries. This allows us to employ the same probe to compare the orbital dynamics within these two phases and to investigate how the differences in background geometry manifest in the response of circular orbits to perturbations.

Orbital dynamics offers a way to distinguish these coexisting geometries. Thermodynamic phase transitions of AdS black holes have been associated with properties of circular null geodesics \cite{WLW2019,XWLW2019,KRPAA2020}, the near-singularity Kasner exponent \cite{Zhao2026}, and the optical Gaussian curvature at the light ring \cite{Zhang2026}. For an unstable circular orbit, the radial Lyapunov exponent (LE) characterizes the local exponential growth rate of infinitesimal radial perturbations with respect to the chosen time parameter. In Reissner--Nordstr\"om--AdS (RN--AdS) black holes, Guo et al.\ showed that this exponent is a multivalued function of temperature when multiple black hole branches coexist. At the first-order SBH--LBH transition, its value on the thermodynamically preferred branch undergoes a finite jump at coexistence temperature \(T_{\rm p}\), where the preferred phase changes from SBH to LBH. Along the coexistence curve, the magnitude of this jump vanishes as \(\lvert T_{\rm p}/T_{\rm c}-1\rvert^{1/2}\) as the coexistence temperature approaches the critical temperature \(T_{\rm c}\) \cite{Guo2022}. Related studies have extended this approach to other AdS black holes and to Lifshitz and hyperscaling-violating geometries, and de Sitter spacetimes~\cite{Yang2023,LTW2023,Gogoi2024,Shukla2024,Kumara2024,Chen2025,DLMG2025}. These studies establish the exponent as a useful dynamical probe of black hole phase transitions and motivate a closer examination of the factors governing the critical amplitude of the exponent difference between the coexisting phases.

Near the critical point, provided that the selected unstable circular-orbit branch extends smoothly to the critical background, the LE can be expanded to first order in the horizon radius. The leading SBH--LBH difference is then proportional to the horizon radius separation, with a coefficient determined by the derivative of the exponent along this branch at criticality. Since the horizon radius separation scales as the square root of the distance from criticality, the critical amplitude is proportional to the product of the thermodynamic amplitude of the horizon radius separation and the critical derivative of the exponent \cite{Shukla2024}. For spinning test particles, this critical derivative acquires a spin dependence through spin--curvature coupling, which modifies the circular orbit and its radial stability, while the black hole coexistence conditions remain independent of the particle spin. At fixed particle total angular momentum, the two phases can therefore exhibit different linear responses to spin. Even if their LEs vary in the same direction, unequal response coefficients make the difference between the two exponents spin-dependent. The key question is how the difference between the two linear spin responses scales relative to the horizon radius separation near criticality. If it is proportional to this separation with a finite nonzero coefficient, it gives rise to a finite first-order spin correction to the critical amplitude.

In this work, we investigate neutral spinning test particles in four-dimensional RN--AdS black holes, focusing on how spin--curvature coupling modifies the orbital instability of each coexisting phase and how the resulting difference between their linear spin responses affects the critical amplitude of the SBH--LBH LE difference. We obtain the exponent by linearizing the reduced radial equations about the selected unstable circular orbits and compare the two phases at each coexistence point with the same particle total angular momentum and signed spin. We calculate the derivatives of the exponent with respect to spin at zero spin in both phases and track their difference along the coexistence line, examining its role in the near-critical square-root scaling and the first-order spin correction to the critical amplitude. We compare the numerically extracted amplitude with the analytical prediction based on the critical horizon-radius derivative and determine the critical limit of the ratio of the LE difference to the dimensionless latent heat. Finally, the common parameter domain in which the selected radially unstable circular orbit with a timelike four-velocity exists in both phases is identified.

The remainder of this paper is organized as follows. In section~\ref{sec2}, we derive the reduced radial equations and obtain the radial LE with respect to coordinate time. In section~\ref{sec3}, we compare the unstable circular orbits and their spin responses in the coexisting small and large black hole phases, analyze the critical behavior of the exponent difference, and identify the parameter range in which both phases admit radially unstable circular orbits with timelike four-velocities. Section~\ref{sec4} is devoted to our conclusions and discussion. The appendices establish the equivalence between the radial linearization and effective potential methods for computing the exponent and derive the near-critical expansion of the horizon radius difference between the coexisting phases.

\section{RN--AdS black hole thermodynamics and spinning particle dynamics}
\label{sec2}

\subsection{Thermodynamics of RN–AdS black holes}
\label{sec2.1}

In standard spherical coordinates, the metric of the four-dimensional RN--AdS black hole is given by

\begin{equation}
	ds^2=-f(r)\,dt^2+\frac{dr^2}{f(r)}
	+r^2\left(d\theta^2+\sin^2\theta\,d\phi^2\right),
	\label{metric1}
\end{equation}

\noindent with the electromagnetic potential, $A=A_\mu dx^\mu=-\frac{Q}{r}\,dt$, where

\begin{equation}
	f(r)=1-\frac{2M}{r}+\frac{Q^2}{r^2}+\frac{r^2}{\ell^2},
	\quad \Lambda=-\frac{3}{\ell^2}.
	\label{metric2}
\end{equation}

\noindent Here $M$ and $Q$ are the black hole mass and electric charge, and $\ell$ is the AdS radius. In the extended thermodynamic description, where the cosmological constant is treated as a thermodynamic pressure, $P_{\rm th}=-\frac{\Lambda}{8\pi}=\frac{3}{8\pi\ell^2}$, and the black hole mass is interpreted as the thermodynamic enthalpy rather than the internal energy \cite{KM2015,KMT2017,NTW2012}. We work in the canonical ensemble at fixed black hole charge. At each pressure, the black hole backgrounds are parameterized by the horizon radius $r_+$. The horizon condition $f(r_+)=0$ fixes the mass parameter,

\begin{equation}
M(r_+,P_{\rm th},Q)=\frac{r_+}{2}+\frac{Q^2}{2r_+}+\frac{4\pi P_{\rm th}}{3}r_+^3.
\label{mass}
\end{equation}

\noindent In the extended first law, $M$ plays the role of enthalpy. In the metric \eqref{metric2}, it takes the value appropriate to each thermodynamic state. The Hawking temperature and Bekenstein--Hawking entropy are

\begin{equation}
T=\frac{1}{4\pi r_+}\left(1-\frac{Q^2}{r_+^2}+8\pi P_{\rm th}r_+^2\right),
\quad
S_{\rm BH}=\pi r_+^2.
\label{eq:TE}
\end{equation}

\noindent The Hawking temperature is defined with respect to the same time $t$ that we use below to define the radial LE. At fixed black hole charge and pressure, the Gibbs free energy is given by

\begin{equation}
G=M-TS_{\rm BH}
=\frac{r_+}{4}+\frac{3Q^2}{4r_+}
-\frac{2\pi P_{\rm th}}{3}r_+^3.
\label{eqG}
\end{equation}

The local thermodynamic stability of a branch is determined by the heat capacity at fixed pressure and charge~\cite{Chamblin1999},

\begin{equation}
C_{P_{\rm th},Q}
=T\left(\frac{\partial S_{\rm BH}}{\partial T}\right)_{P_{\rm th},Q}
=\frac{2\pi r_+ T}
{(\partial T/\partial r_+)_{P_{\rm th},Q}}.
\label{eq:capacity}
\end{equation}

\noindent For \(P_{\rm th}<P_{\rm c}\), the function \(T(r_+)\) has two turning points, giving rise to three black hole branches over a certain temperature interval. The SBH and LBH branches have positive heat capacities, whereas the intermediate black hole (IBH) branch has a negative heat capacity. Among the locally stable branches, the one with lower free energy is thermodynamically preferred. The equality of the free energies of the SBH and LBH branches determines the first-order coexistence line. At the critical point, the two turning points merge and satisfy

\begin{equation}
\left(\frac{\partial T}{\partial r_+}\right)_{P_{\rm th},Q}=
\left(\frac{\partial^2 T}{\partial r_+^2}\right)_{P_{\rm th},Q}=0.
\end{equation}

\noindent For $Q\ne0$, the criticality conditions give~\cite{KM2012},

\begin{equation}
r_{\rm c}=\sqrt{6}\,|Q|,
\qquad
P_{\rm c}=\frac{1}{96\pi Q^2},
\qquad
T_{\rm c}=\frac{1}{3\sqrt{6}\,\pi|Q|}. 
\label{eq:CP}
\end{equation}

\noindent Above the critical pressure, the temperature is monotonic in the horizon radius and the small--large black hole coexistence line terminates at $(P_{\rm c},T_{\rm c})$. At a coexistence point below the critical pressure, the two phases share the same temperature, pressure and charge, but have different horizon radii and masses~\cite{Gunasekaran2012}. In the test-particle approximation, the thermodynamic coexistence conditions are independent of the particle dynamics. We therefore compare circular orbits at fixed particle angular momentum and spin in the two coexisting black hole backgrounds.

\subsection{Spinning particle dynamics}
\label{sec2.2}

For a neutral spinning test particle, the Lorentz force vanishes. In the pole--dipole approximation, we retain the gravitational spin--curvature coupling while neglecting electromagnetic dipole interactions and all multipole moments beyond dipole order. The particle's motion is therefore governed by the Mathisson--Papapetrou--Dixon (MPD) equations~\cite{HH},

\begin{align}
\frac{Dp_\mu}{D\tau}&=-\frac12 R_{\mu\nu\alpha\beta}u^\nu S^{\alpha\beta},\label{MPD1}\\
\frac{DS^{\mu\nu}}{D\tau}&=p^\mu u^\nu-p^\nu u^\mu.\label{MPD2}
\end{align}

\noindent Here $u^\mu=dx^\mu/d\tau$ is the four-velocity, and $\tau$ denotes the proper time. The mass-normalized momentum and spin tensor, $p^\mu=\tilde p^\mu/m$ and $S^{\mu\nu}=\tilde S^{\mu\nu}/m$ are used, where $\tilde p^\mu$ and $\tilde S^{\mu\nu}$ are the particle's four-momentum and spin tensor, respectively, and $m$ is the particle's mass defined by $m^2=-\tilde p_\mu\tilde p^\mu$. To fix the representative worldline, we impose the Tulczyjew--Dixon spin supplementary condition (TDSSC)~\cite{WT1,WT2},

\begin{equation}
S^{\mu\nu}p_\nu=0.
\label{eq:tdssc}
\end{equation}

\noindent For the pole--dipole dynamics considered here, the MPD equations together with the TDSSC ensure the conservation of mass and spin magnitude. In terms of the mass-normalized variables, these conserved quantities are expressed as

\begin{equation}
p_\mu p^\mu=-1,\quad \frac12 S_{\mu\nu}S^{\mu\nu}=S^2,
\label{Normal}
\end{equation}

\noindent where $S$ denotes the signed specific-spin parameter, with its sign specifying the spin orientation. 

The RN--AdS geometry is invariant under reflection across the equatorial plane. We restrict the motion to the equatorial plane, with the particle's spin vector normal to it. Thus, we have $\theta=\frac{\pi}{2}$, $p_\theta=0$ and $S^{\theta\mu}=0$, which define an invariant sector of the MPD dynamics. With the orientation chosen as \(\epsilon^{tr\phi}=1/r\) in the \((t,r,\phi)\) subspace, the TDSSC and the spin normalization give the independent nonvanishing components of the spin tensor,

\begin{equation}
S^{t\phi}=-\frac{S}{r}p_r,\quad S^{tr}=\frac{S}{r}p_\phi,\quad S^{r\phi}=\frac{S}{r}p_t.
\label{eq:spin_components}
\end{equation}

\noindent The sign of \(S\) specifies the spin orientation in this convention. Unless stated otherwise, all expressions below are evaluated at $\theta=\pi/2$.

The stationarity and axial symmetry of the RN--AdS spacetime lead to the conserved specific energy $E$ and total specific angular momentum $J$, respectively.

\begin{align}
E&=-p_t-\frac{Sf'}{2r}p_\phi,\label{eq:energy}\\
J&=p_\phi+Sp_t,
\label{eq:momentum}
\end{align}

\noindent where a prime denotes differentiation with respect to $r$. The spin-dependent terms arise from the spin contributions to the conserved quantities associated with the Killing vectors. When the total specific angular momentum is fixed,  the particle's orbital contribution $p_\phi$ can vary with the orbital radius and the spin. This distinction is important when comparing circular orbits at different spin values but the same angular momentum. Solving Eqs.~\eqref{eq:energy} and \eqref{eq:momentum}, we obtain

\begin{equation}
p_t=-\frac{\mathcal N_t}{\mathcal C},\qquad
p_\phi=\frac{\mathcal N_\phi}{\mathcal C},
\label{ptphi}
\end{equation}

\noindent with

\begin{equation}
\mathcal N_t=E+\frac{Sf'}{2r}J,\quad \mathcal N_\phi=J+SE, \quad
\mathcal C=1-\frac{S^2f'}{2r}.
\label{eq:C_linear}
\end{equation}

\noindent We restrict the analysis to the domain $\mathcal C\ne0$, where the conserved quantities determine $p_t$ and $p_\phi$ uniquely at each radius. Substituting Eq.~\eqref{ptphi} into the mass-shell condition $g^{\mu\nu}p_\mu p_\nu=-1$, we get

\begin{equation}
p_r^2=P(r)=\frac{1}{f(r)}\left(-1+\frac{\mathcal N_t^2}{f(r)\mathcal C^2}
-\frac{\mathcal N_\phi^2}{r^2\mathcal C^2}\right).
\label{eq:radial_P}
\end{equation}

\noindent The condition $P(r)\geq0$ is necessary for the radial momentum to be real. In the spinless limit, this expression reduces to $f^2p_r^2=E^2-f\left(1+\frac{J^2}{r^2}\right)$, as expected for a neutral massive particle in RN--AdS spacetime. For a spinning particle, $\mathcal N_t$ and $\mathcal N_\phi$ encode the spin-induced coupling between the conserved energy and angular momentum in the radial constraint. 

For the equatorial motion considered here, the TD momentum–velocity relation gives \(dr/dt=p^r/p^t\), as shown in appendix A. Using $p^r=fp_r$ and $p^t=-p_t/f$, we find the coefficient relating $dr/dt$ to $p_r$,

\begin{equation}
H(r)=\frac{f^2(r)}{-p_t(r)}
=\frac{f^2(r)\mathcal C(r)}{\mathcal N_t(r)}.
\label{eq:Hg}
\end{equation}

\noindent Since $\dot r=H(r)p_r$, differentiating $p_r^2=P(r)$ with respect to $t$ at fixed $E,J,S$ gives the reduced radial system

\begin{equation}
\frac{dr}{dt}=H(r)p_r,\qquad
\frac{dp_r}{dt}=\frac12 H(r)P'(r).
\label{eq:reduce}
\end{equation}

\noindent For $p_r\ne0$, the second equation follows directly from differentiating the mass-shell condition and extends continuously to regular turning points. For a regular exterior orbit with future-directed timelike momentum, $H(r_0)>0$. A circular orbit is a fixed point of Eq.~\eqref{eq:reduce} on the mass shell and satisfies

\begin{equation}
P(r_0)=P'(r_0)=0.
\label{eq:P_circular}
\end{equation}

\noindent Following the stability matrix approach used for spinless particles \cite{Cardoso2009,LG2022}, we linearize the system \eqref{eq:reduce} about the circular orbit $(r,p_r)=(r_0,0)$ at fixed $E,J,S$  and get

\begin{equation}
\frac{d}{dt}\begin{pmatrix}
\delta r\\ \delta p_r
\end{pmatrix}=\begin{pmatrix}0&H(r_0)\\[2pt]
\frac12 H(r_0)P''(r_0)&0
\end{pmatrix}
\begin{pmatrix}
\delta r\\ \delta p_r
\end{pmatrix}.
\label{eq:JCB}
\end{equation}

\noindent For $P''(r_0)>0$, the positive eigenvalue of the Jacobian matrix gives the LE,

\begin{equation}
\lambda =H(r_0)\sqrt{\frac{P''(r_0)}{2}},
\label{LE}
\end{equation}

\noindent which measures the local radial instability of the equatorial circular orbit. 

\section{Spin dependence and critical behaviour of the LE across the small–large black hole transition}
\label{sec3}

We examine the radial LE along the thermodynamic branches of the RN--AdS black hole and compare its values in the two coexisting phases. Without loss of generality, we take \(Q>0\) throughout the following analysis. At fixed black hole charge, a reduced pressure

\begin{equation}
p=\frac{P_{\rm th}}{P_{\rm c}},
\label{reduced p}
\end{equation}

\noindent is defined, where $P_{\rm c}$ is given in Eq.~\eqref{eq:CP}. At fixed $p$, the thermodynamic branches are parameterized by the horizon radius. For $0<p<1$, the SBH and LBH phases coexist at the temperature $T_{\rm coex}(p)$ where their Gibbs free energies coincide. The corresponding horizon radii satisfy

\begin{equation}
\begin{aligned}
T(r_+^{\rm S};P_{\rm th},Q)
&=T(r_+^{\rm L};P_{\rm th},Q)=T_{\rm coex}(p),\\
G(r_+^{\rm S};P_{\rm th},Q)
&=G(r_+^{\rm L};P_{\rm th},Q),
\qquad r_+^{\rm S}<r_+^{\rm L}.
\end{aligned}
\label{eq:rnads_coexistence_conditions}
\end{equation}

\noindent The mass of each background is determined from Eq.~\eqref{mass} using its horizon radius. We introduce the dimensionless quantities

\begin{equation}
s=\frac{S}{Q}, \qquad j=\frac{J}{Q}, \qquad \bar\lambda=Q\lambda.
\label{eq:dimensionless_quantities}
\end{equation}

\noindent For each black hole background and prescribed spin $s$, we solve Eq.~\eqref{eq:P_circular} for the circular-orbit radius $r_0$ and the conserved energy $E$. We then compute the exponent from Eq.~\eqref{LE}, taking the radial derivatives at fixed $E$, $J$ and $s$ on the given background and evaluating them at $r=r_0$. The particle's energy and radius are determined separately for the two phases. At coexistence, we compare the two orbits at the same $j$ and $s$ using a common normalization of the Killing time. When both phases admit a physically admissible unstable circular orbit, the signed jump

\begin{equation}
\Delta_{\bar\lambda}(p,s)=\bar\lambda_{\rm SBH}(p,s)
-\bar\lambda_{\rm LBH}(p,s),
\label{eq:rnads_lyapunov_jump}
\end{equation}

\noindent is defined, where the subscripts $\mathrm{SBH}$ and $\mathrm{LBH}$ denote the two coexisting backgrounds. The exponents are evaluated on the respective unstable circular orbits at
$T=T_{\rm coex}(p)$ for the same $j$ and $s$. A positive $\Delta_{\bar\lambda}$ indicates faster growth of linear radial perturbations in coordinate time on the SBH background.

\begin{figure*}[htbp]
	\centering
	\subcaptionbox{}{\includegraphics[width=0.32\textwidth]{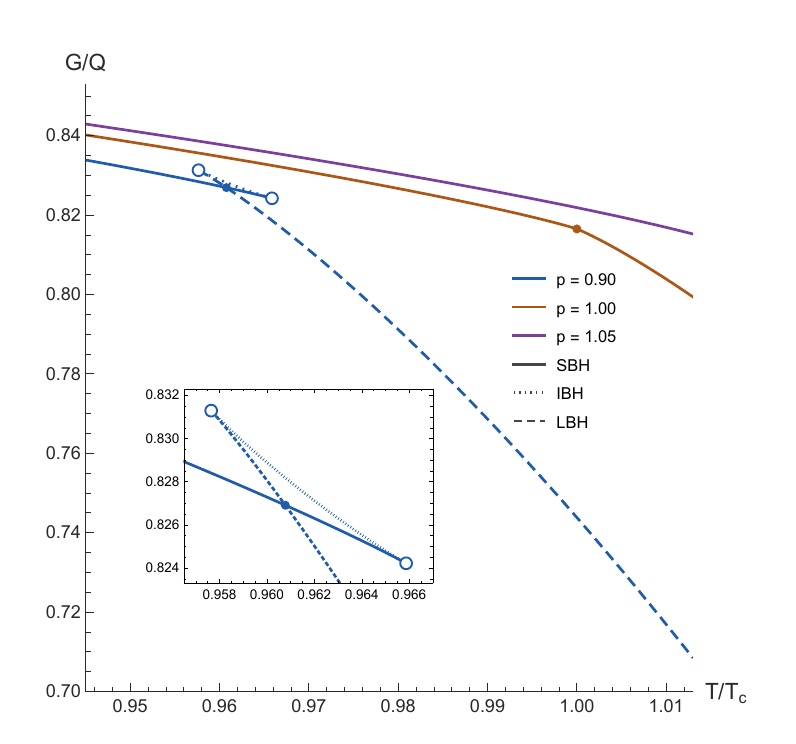}}
	\subcaptionbox{}{\includegraphics[width=0.32\textwidth]{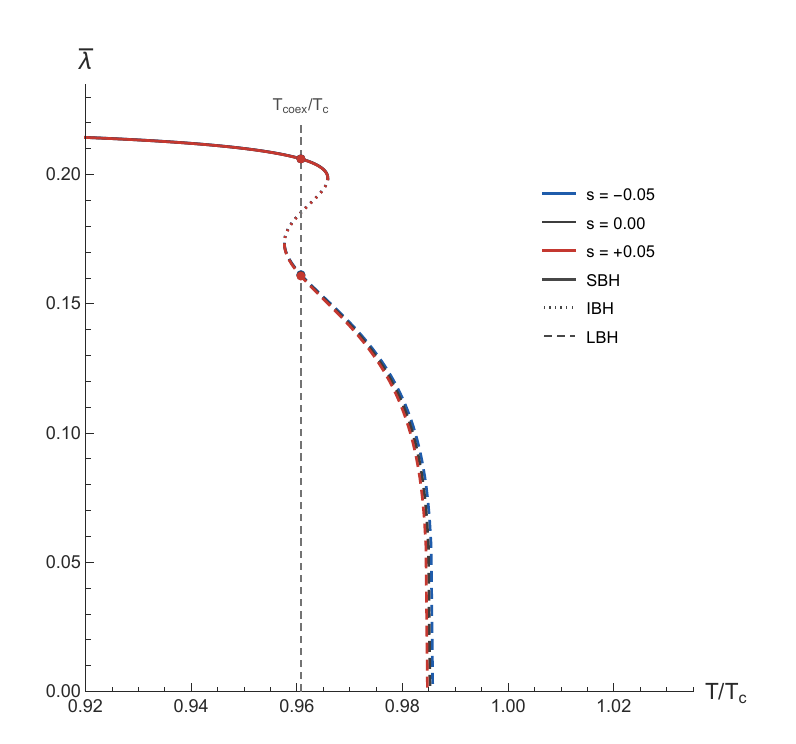}}
	\subcaptionbox{}{\includegraphics[width=0.32\textwidth]{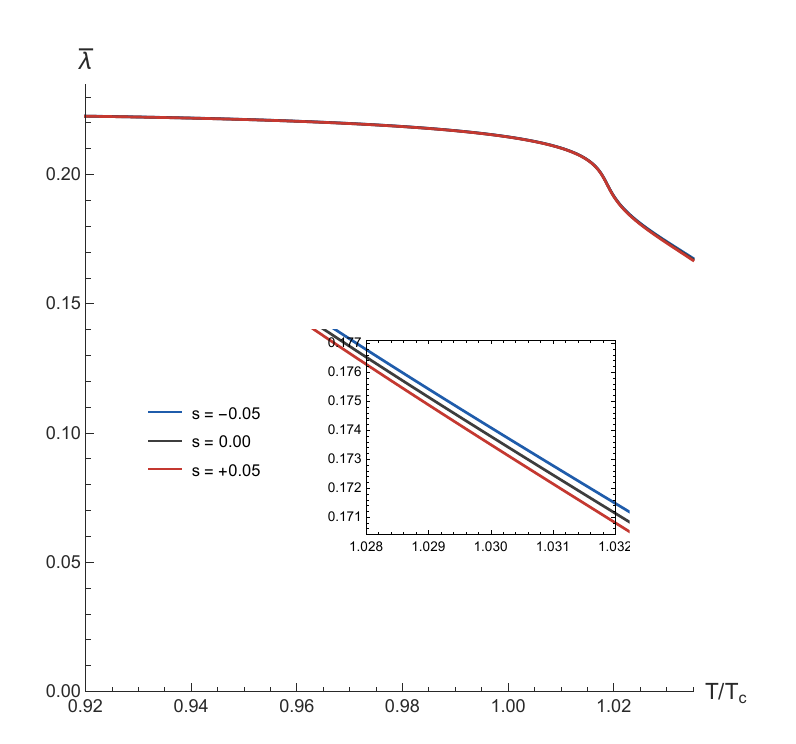}}
\caption{Thermodynamic branches of RN--AdS black holes and the dimensionless LE of a spinning test particle at fixed black hole charge $Q$. (a) Gibbs free energy $G/Q$ versus $T/T_{\rm c}$. The inset enlarges the coexistence crossing at $p=0.90$. (b,c) Radial LE $\bar\lambda$ versus $T/T_{\rm c}$ at $p=0.90$ and $1.05$, respectively, with $j=45.00$ in both panels. The vertical dashed line in (b) marks $T_{\rm coex}/T_{\rm c}$. The inset in (c) magnifies the separation between the spin curves.}
	\label{fig1}
\end{figure*}

Figure~\ref{fig1} illustrates the behavior of the radial LE of a spinning test particle across the small--large black hole phase transition in RN--AdS black holes. Panel~(a) shows the normalized Gibbs free energy $G/Q$ as a function of the reduced temperature $T/T_{\rm c}$ at the fixed black hole charge. At the pressure $p=0.90$, the free energy exhibits a swallowtail structure. The inset enlarges the crossing of the SBH and LBH branches, where the two phases have equal Gibbs free energy at $T=T_{\rm coex}$. The two phases merge at the critical point $(p,T/T_{\rm c})=(1,1)$, and the free energy is single-valued at the pressure $p=1.05$. Panel~(b) shows the dimensionless exponent $\bar\lambda$ at $p=0.90$. The multivalued dependence on temperature arises because the SBH and LBH branches can correspond to different backgrounds at the same temperature. The equilibrium profile is obtained by following the branch with the lowest Gibbs free energy. At the coexistence temperature, marked by the vertical dashed line, the two coexisting backgrounds have equal Gibbs free energy but different values of exponent for each spin. At the fixed angular momentum $j$ and spin $s$, radial perturbations grow faster in coordinate time in the SBH phase. As the temperature crosses $T_{\rm coex}$ from below, the equilibrium background switches to the phase with the smaller exponent, producing a finite downward jump in $\bar\lambda$. The jump therefore provides a dynamical signature of the first-order transition for the selected circular orbits.

Panel~(c) shows the corresponding results at a pressure of $p=1.05$. For each spin case displayed, the exponent decreases continuously along the same thermodynamic branch, with a steeper decline at higher temperatures. The three curves lie close together in the main panel, but the inset magnifies the ordering $\bar\lambda_{s=-0.05}>\bar\lambda_{s=0.00}>\bar\lambda_{s=+0.05}$ over the temperature interval shown. The finite jump observed in Panel~(b) is associated with a transition to a thermodynamically preferred phase. In the test-particle approximation, $T_{\rm coex}$ is determined solely by black hole thermodynamics and is independent of the particle spin. Conversely, on the branch shown in Panel~(c), the dependence of the local radial instability on spin remains clearly discernible.

\begin{figure*}[htbp]
	\centering
	\subcaptionbox{}{\includegraphics[width=0.32\textwidth]{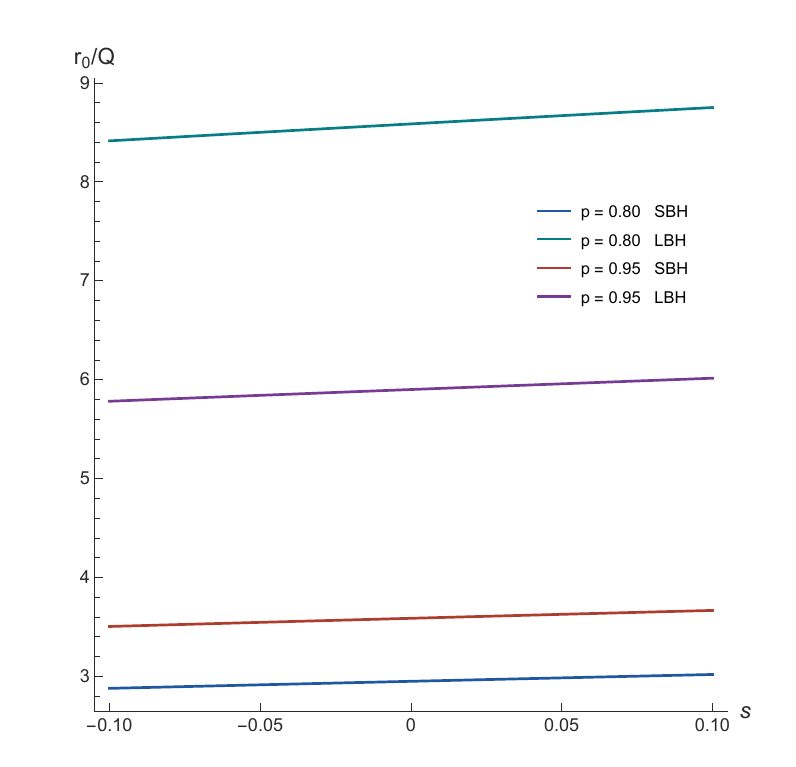}}
	\subcaptionbox{}{\includegraphics[width=0.32\textwidth]{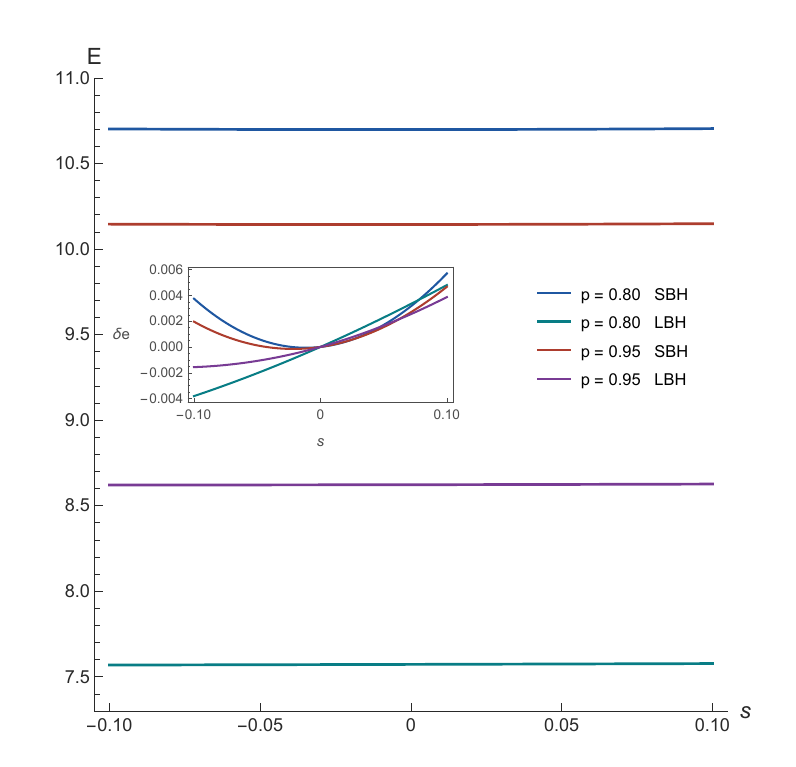}}
	\subcaptionbox{}{\includegraphics[width=0.32\textwidth]{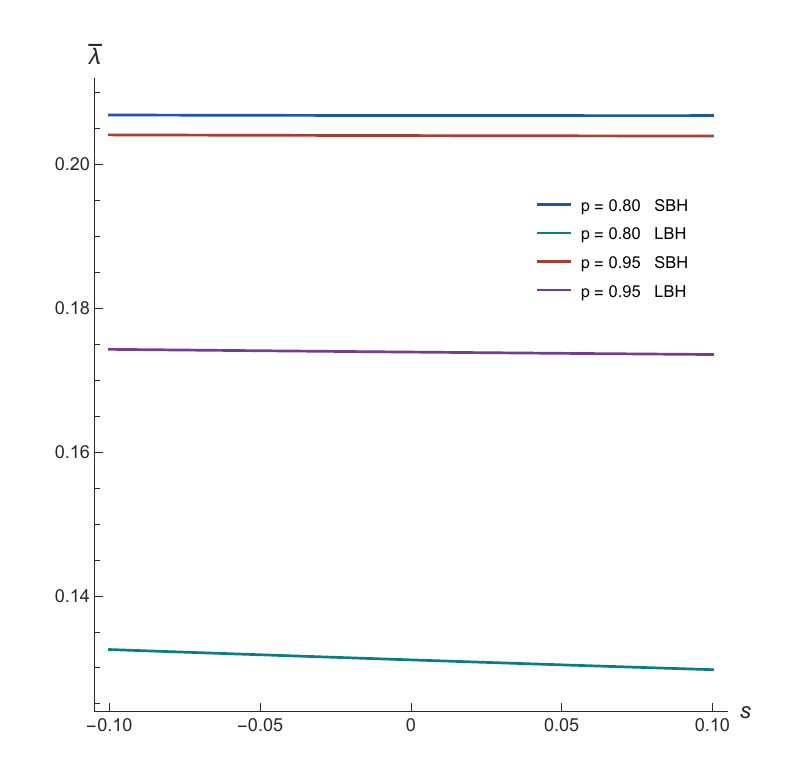}}
\caption{Spin dependence of the properties of unstable circular orbits in the coexisting SBH and LBH phases at fixed $j=45.00$. Panels~(a), (b) and (c) show the dimensionless orbital radius $r_0/Q$, the specific energy $E$, and the dimensionless radial LE $\bar\lambda$, respectively, as functions of the signed spin $s$. The inset in panel~(b) shows the specific energy shift $\delta e=E(s)-E(0)$ relative to the spinless orbit at the same pressure and in the same phase.}
	\label{fig2}
\end{figure*}

Figure~\ref{fig2} compares the spin dependence of unstable circular orbits in the coexisting SBH and LBH phases. For each of the two pressures, $p=0.80$ and $0.95$, we evaluate the orbits on both backgrounds at the corresponding coexistence temperature, with the angular momentum fixed at $j=45.00$. In panel~(a), the orbital radius increases approximately linearly with the spin $s$ on all four backgrounds. Since the background is fixed along each curve, this increase shows an outward shift of the orbit. At the fixed pressure and spin, the orbital radius is larger in the LBH phase. Comparing the two pressures at the same spin, we find that the SBH orbit has a larger radius at $p=0.95$ than at $p=0.80$, while the LBH orbit has a smaller radius. The difference between the two orbital radii is therefore smaller at $p=0.95$. Panel~(b) gives the particle's specific energy on the selected orbit. At the fixed pressure and spin, the energy is higher in the SBH phase. Compared with $p=0.80$, the energy at $p=0.95$ is lower in the SBH phase and higher in the LBH phase, reducing the energy difference between the phases. The spin-induced energy shifts are small on the scale of the main panel. The inset resolves these shifts relative to the spinless orbit on each background. Over the interval shown, the shift increases monotonically with the spin in the LBH phase and first decreases and then increases in the SBH phase.

In panel~(c), the dimensionless LE is larger in the SBH phase at both pressures at the same $j$ and $s$, indicating faster growth of radial perturbations in coordinate time. The exponent varies only weakly with the spin in this phase. In the LBH phase, this exponent decreases more noticeably as the spin increases, especially at $p=0.80$. The difference between the two exponents thus increases with the spin over the range shown. Therefore, the three panels show that the outward displacement of the orbit in both phases is accompanied by distinct responses of the conserved energy and the radial instability rate. The direction of orbital displacement alone is therefore insufficient to explain the stronger spin dependence of the exponent in the LBH phase. We next quantify how the spin modifies the difference $\Delta_{\bar\lambda}(p,s)$ along the coexistence curve.

\begin{figure*}[htbp]
	\centering
	\subcaptionbox{}{\includegraphics[width=0.32\textwidth]{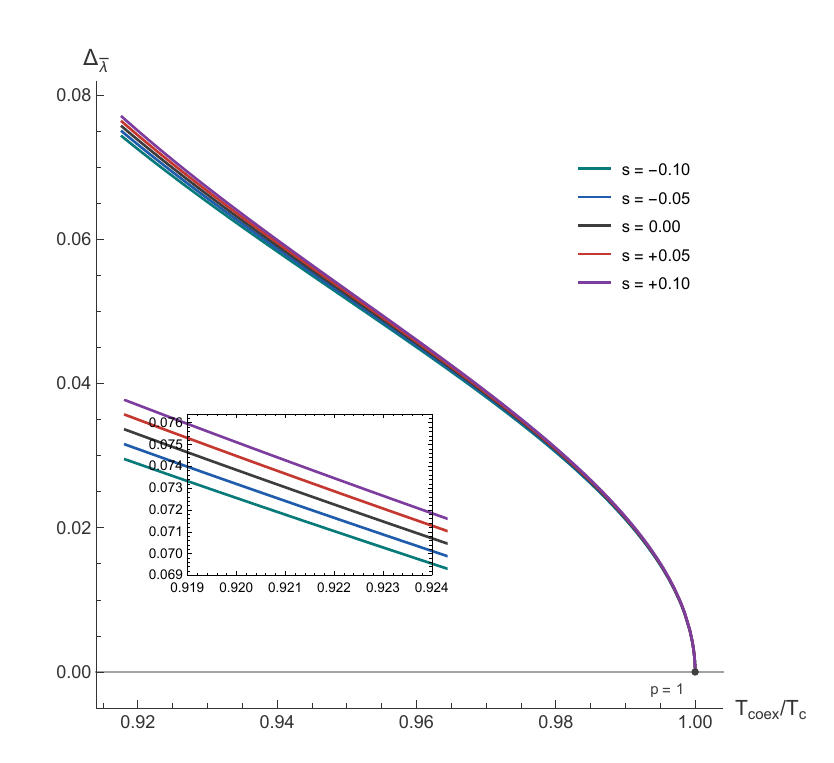}}
	\subcaptionbox{}{\includegraphics[width=0.32\textwidth]{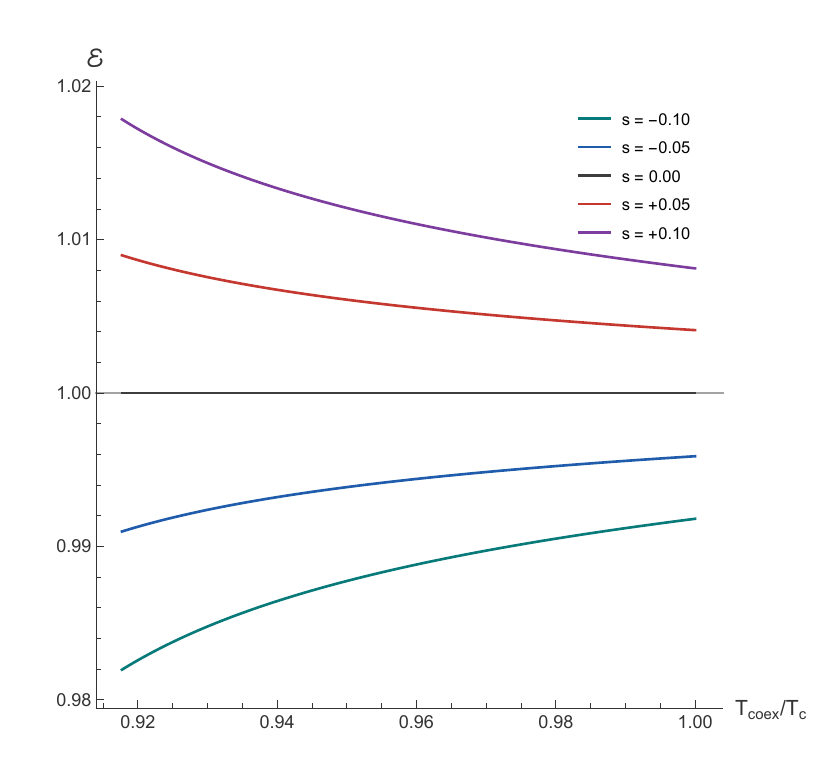}}
	\subcaptionbox{}{\includegraphics[width=0.32\textwidth]{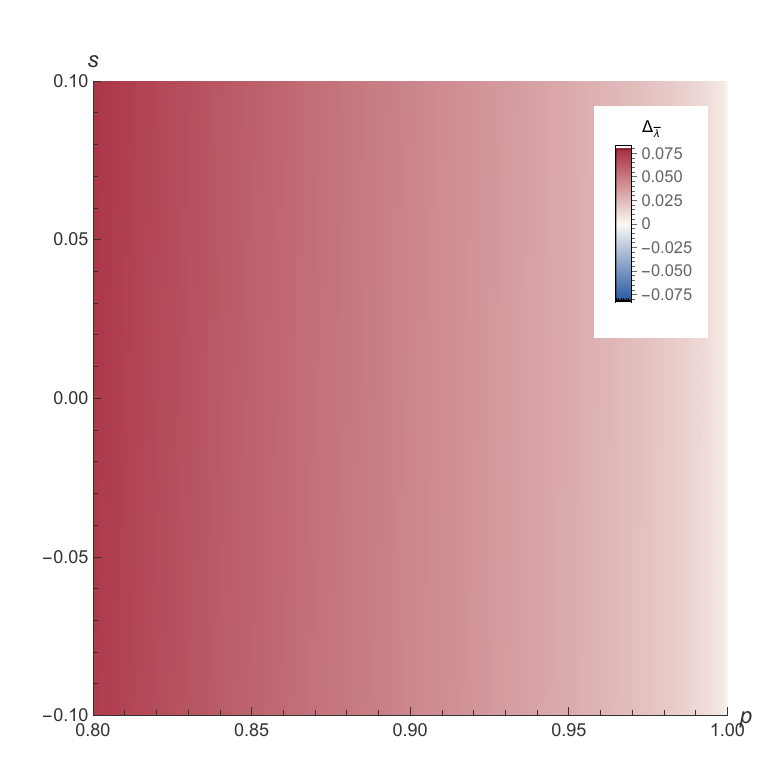}}
\caption{Spin dependence of the LE difference between the coexisting SBH and LBH phases at fixed $j=45.00$. (a) $\Delta_{\bar\lambda}=\bar\lambda_{\rm SBH}-\bar\lambda_{\rm LBH}$ as a function of the reduced coexistence temperature $T_{\rm coex}/T_{\rm c}$. The inset magnifies the separation between the curves at lower temperatures, and the filled dot	marks the critical point at $p=1.00$. (b) $\mathcal{E}(p,s)=\Delta_{\bar\lambda}(p,s)/\Delta_{\bar\lambda}(p,0)$ as a function of	$T_{\rm coex}/T_{\rm c}$, with $\mathcal{E}=1.00$ denoting the spinless reference. (c) Colour map of $\Delta_{\bar\lambda}(p,s)$ in the $(p,s)$ plane. }
\label{fig3}
\end{figure*}

Figure~\ref{fig3} extends the comparison in figure~\ref{fig2} from two representative coexistence points to the interval $0.80\leq p<1$. At each pressure, the SBH and LBH backgrounds are evaluated at the corresponding coexistence temperature $T_{\rm coex}(p)$. We quantify the spin dependence of the difference between the radial instability rates of the two coexisting phases through $\Delta_{\bar\lambda}(p,s)=\bar\lambda_{\rm SBH}(p,s) -\bar\lambda_{\rm LBH}(p,s)$. Panel~(a) shows that, for each spin considered, $\Delta_{\bar\lambda}$ decreases as the reduced coexistence temperature increases and tends to zero at the critical point. As the two backgrounds approach the same critical solution, their LEs approach a common value provided that the selected orbits continue smoothly to the same critical orbit. At a fixed coexistence point, $\Delta_{\bar\lambda}$ increases with the spin. This phenomenon is particularly clear in the inset at the lower-temperature end of the plotted range. At the fixed charge, the spin response of the difference is

\begin{equation}
\left.\frac{\partial \Delta_{\bar\lambda}}{\partial s}\right|_{p,j}
=\left.\frac{\partial\bar\lambda_{\rm SBH}}{\partial s}\right|_{p,j}
-\left.\frac{\partial\bar\lambda_{\rm LBH}}{\partial s}\right|_{p,j}.
\end{equation}

\noindent This relation at $p=0.80$ and $0.95$ has been illustrated in panel (c) of Figure~\ref{fig2}. As the spin increases, the exponent varies only weakly in the SBH phase and decreases more noticeably in the LBH phase. The reduction of the radial instability rate in the LBH phase thus widens the gap between the two exponents even when the SBH rate is nearly unchanged.

Panel~(b) quantifies this modulation using the spinless result $\Delta_{\bar\lambda}(p,0)$ at the same coexistence point as a reference. For the positive spins shown, $\mathcal{E}(p,s)=\Delta_{\bar\lambda}(p,s)/\Delta_{\bar\lambda}(p,0)>1$, whereas $\mathcal{E}(p,s)<1$ for the negative spins shown. At the low-temperature end of the plotted interval, the magnitude of the relative change is about $2\%$ for $s=\pm0.10$. The curves move closer to the reference level $\mathcal{E}=1$ toward the critical point, with a spin dependence still discernible in the near-critical region shown. Here $\Delta_{\bar\lambda}$ measures the difference in the radial instability rates, and $\mathcal{E}-1$ measures its fractional change relative to the spinless case. Since both $\Delta_{\bar\lambda}(p,s)$ and $\Delta_{\bar\lambda}(p,0)$ vanish as $p\to1^-$, any limiting value of $\mathcal{E}$ must be obtained by approaching the critical point along the coexistence curve.

Panel~(c) shows that $\Delta_{\bar\lambda}$ remains positive throughout the plotted domain. At the same temperature, pressure, black hole charge, and particle parameters, radial perturbations of the selected orbit therefore grow faster on the SBH background. No interior $\Delta_{\bar\lambda}=0$ contour or reversal of this ordering is observed. A zero of $\Delta_{\bar\lambda}$ at a coexistence point would indicate equal radial instability rates for the selected orbits on two distinct backgrounds. The zero at the critical point arises as the two backgrounds merge. Within the domain considered, the particle spin thus enhances or suppresses the difference between the two instability rates while preserving their ordering.

\begin{figure*}[htbp]
	\centering
	\subcaptionbox{}{\includegraphics[width=0.32\textwidth]{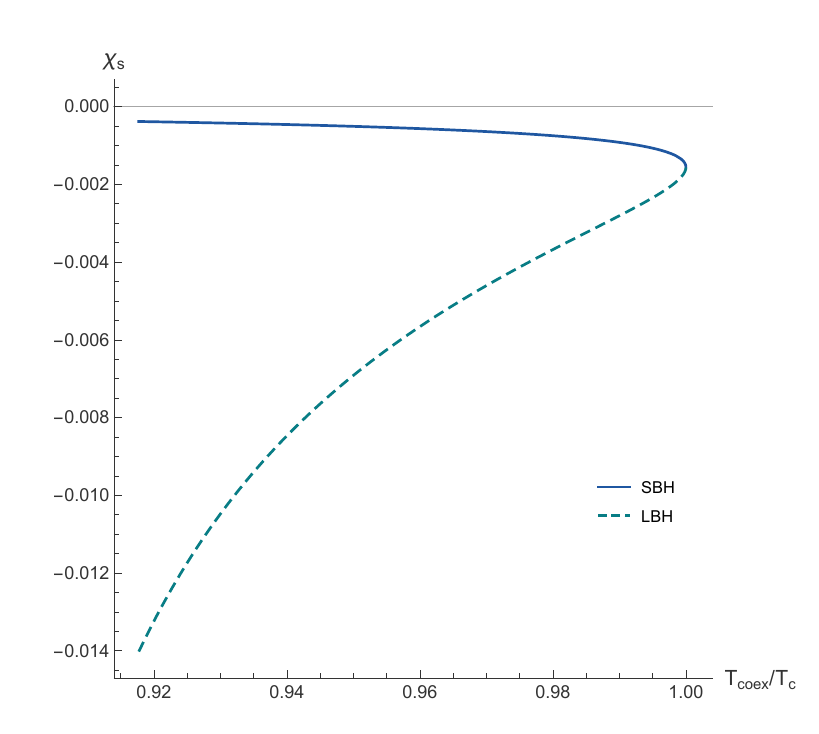}}
	\subcaptionbox{}{\includegraphics[width=0.32\textwidth]{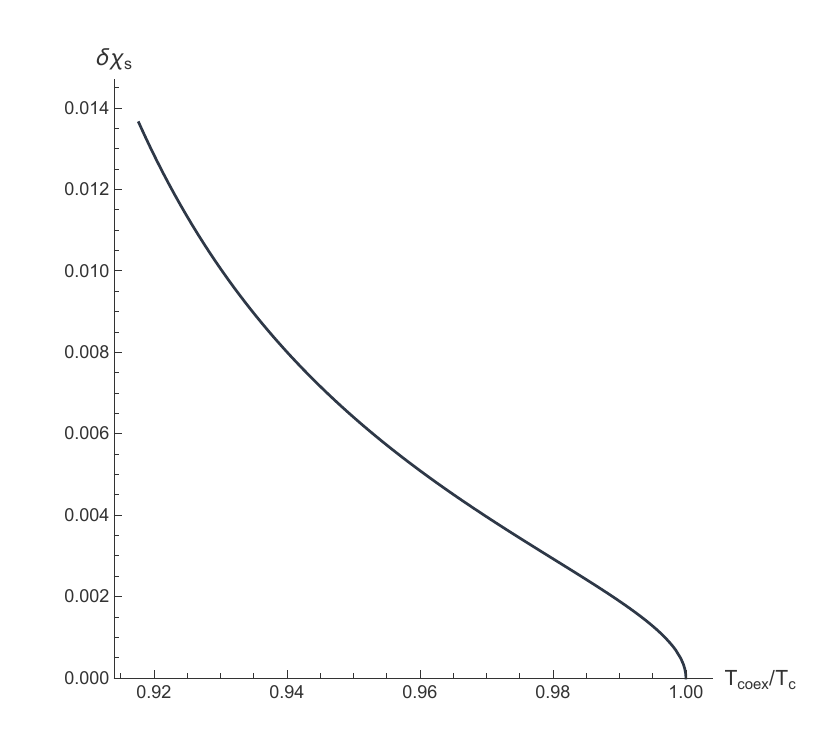}}
	\subcaptionbox{}{\includegraphics[width=0.32\textwidth]{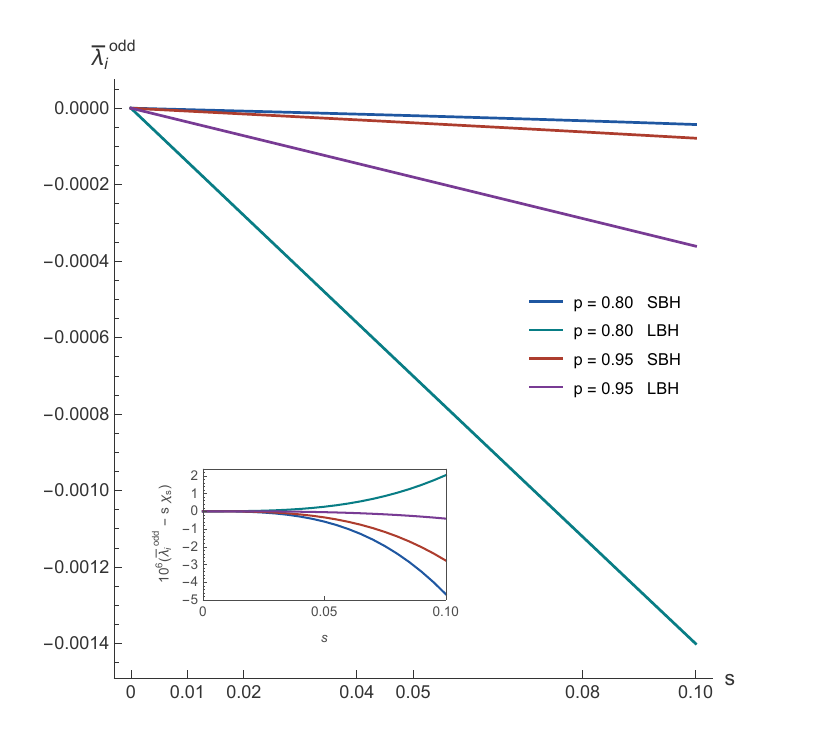}}
\caption{The spin response of the LE in the coexisting SBH and LBH phases at fixed $j=45.00$. Panels~(a) and (b) show the linear responses $\chi_s^i$ and their difference $\delta\chi_s$, respectively, as functions of the reduced coexistence temperature $T_{\rm coex}/T_{\rm c}$. Panel~(c) shows the spin-odd component $\bar\lambda_i^{\rm odd}$ as a function of $s$ for both phases. }
\label{fig4}
\end{figure*}

Figure~\ref{fig4} relates the spin dependence of $\Delta_{\bar\lambda}(p,s)$ in figure~\ref{fig3} to the responses of the two coexisting phases. Panel~(a) shows the linear spin response in each phase,

\begin{equation}
\chi_s^i(p)=\left.\frac{\partial\bar\lambda_i(p,s)}{\partial s}\right|_{s=0},
\qquad
i\in\{\mathrm{SBH},\mathrm{LBH}\}.
\label{spin_response}
\end{equation}

\noindent The derivative is taken along the selected unstable circular-orbit branch at fixed black hole background. It includes the spin-induced changes in the orbital radius and
the particle's conserved energy, as well as the explicit spin dependence of the radial dynamics. Both response coefficients are negative throughout the plotted interval. Thus, increasing the spin near $s=0$ reduces the radial instability rate in both phases. At $p=0.80$ and $0.95$, the magnitudes of the LBH responses are approximately $37.00$ and $4.80$ times those of the SBH responses, respectively. As the critical point is approached along the coexistence curve, the SBH response becomes more negative, whereas the LBH response becomes less negative. The two response coefficients converge to the same finite negative value, indicating that the
critical orbit retains a nonvanishing linear response to the particle spin.

Panel~(b) shows the difference between the two responses,

\begin{equation}
\delta\chi_s(p)=\chi_s^{\rm SBH}(p)-\chi_s^{\rm LBH}(p) =\left.\frac{\partial\Delta_{\bar\lambda}(p,s)}{\partial s}\right|_{s=0}.
\label{responsed}
\end{equation}

\noindent This difference is positive throughout the plotted interval and tends to zero as the coexistence temperature approaches $T_{\rm c}$. At fixed $p$, the small-spin expansion reads

\begin{equation}
\Delta_{\bar\lambda}(p,s)=\Delta_{\bar\lambda}(p,0)+s\,\delta\chi_s(p)+\mathcal{O}(s^2).
\end{equation}

\noindent Near $s=0$, the positive spin therefore increases the exponent difference because it reduces the LBH instability rate more strongly. The negative spin reduces the difference. The linear correction $s\,\delta\chi_s(p)$ vanishes as the critical point is approached at fixed spin. The linear coefficient of the fractional change is $\delta\chi_s(p)/\Delta_{\bar\lambda}(p,0)$. Its critical limit depends on the relative rates at which the numerator and denominator vanish.

Panel~(c) compares the exponents for equal-magnitude spins of opposite sign at $p=0.80$ and $0.95$. The part odd under spin reversal is

\begin{equation}
\bar\lambda_i^{\rm odd}(p,s)=\frac{\bar\lambda_i(p,s)-\bar\lambda_i(p,-s)}{2},
\qquad s\geq 0.
\label{eq:odd_response}
\end{equation}

\noindent For a smooth orbit branch near $s=0$, this quantity satisfies $\bar\lambda_i^{\rm odd}(p,s)=s\chi_s^i(p)+\mathcal{O}(s^3)$. On all four backgrounds, the odd part decreases approximately linearly from zero. Its negative sign indicates a lower radial instability rate for positive spin than for negative spin of the same magnitude. At each pressure, its magnitude is larger in the LBH phase, with the clearest separation at $p=0.80$. The inset shows the residual $\bar\lambda_i^{\rm odd}(p,s)-s\chi_s^i(p)$ scaled by a factor of $10^6$. The leading linear term captures the main trend under spin reversal over the plotted interval, with small higher-order odd corrections visible in the inset.

\begin{figure}
\centering
\subcaptionbox{}{\includegraphics[width=0.32\textwidth]{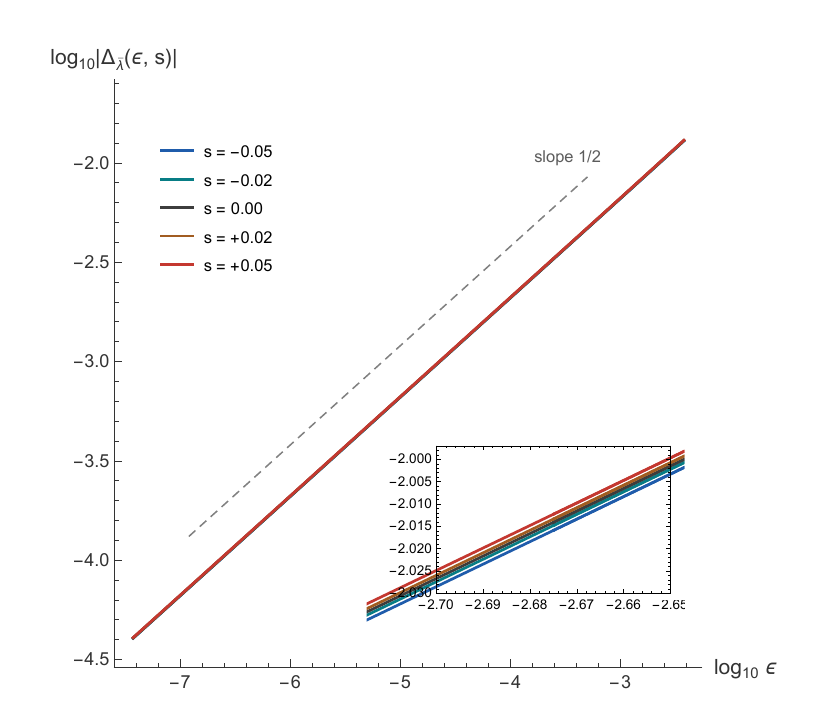}}
\subcaptionbox{}{\includegraphics[width=0.32\textwidth]{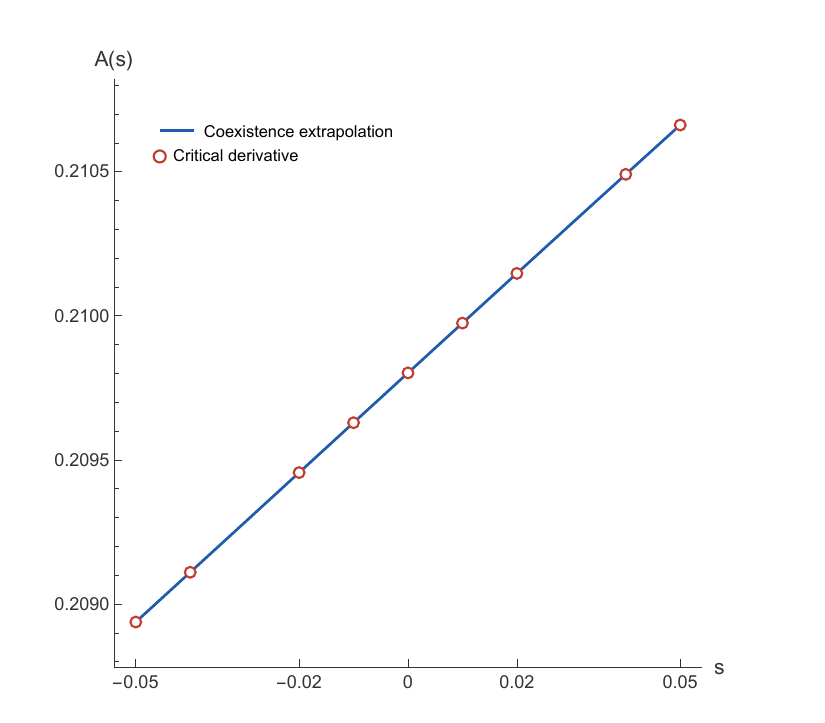}}
\subcaptionbox{}{\includegraphics[width=0.32\textwidth]{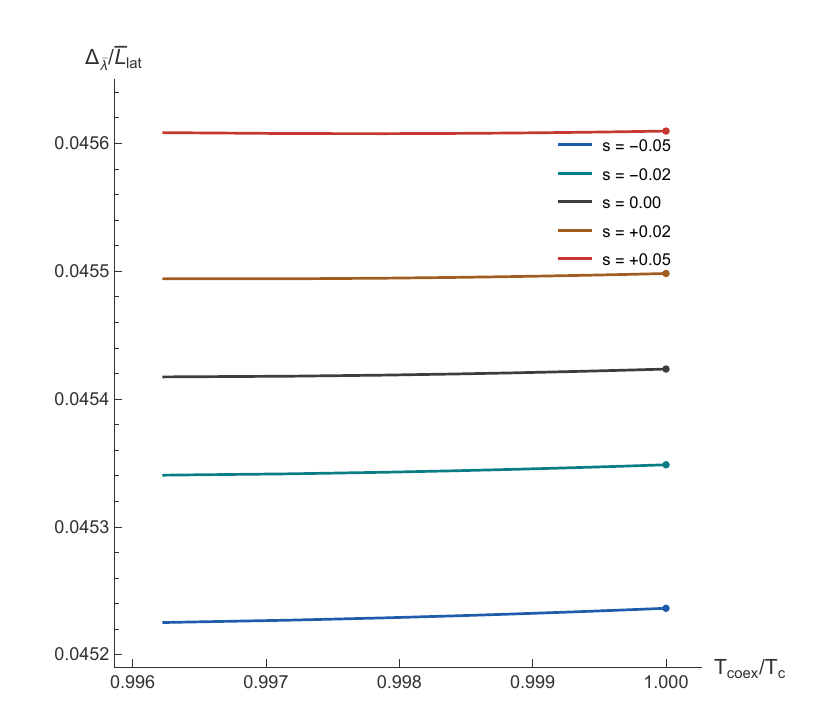}}
\caption{Critical behaviour along the small--large black hole coexistence line at fixed $Q$ and $j=45.00$. (a) $\log_{10}|\Delta_{\bar\lambda}(\epsilon,s)|$ versus $\log_{10}\epsilon$ for $s=0,\pm0.02,\pm0.05$, with $\epsilon=1-T_{\rm coex}/T_c$. The dashed line has slope $1/2$. (b) Critical amplitude $A(s)$ from coexistence-line extrapolation (solid line) and from $-4\sqrt{3}\,B_c(s)$ (open circles). (c) $\Delta_{\bar\lambda}/\bar{L}_{\rm lat}$ versus $T_{\rm coex}/T_c$ 	for the same spins as in panel~(a).}
\label{fig5}
\end{figure}

We now examine the behavior of the LE difference $\Delta_{\bar\lambda}$ when the critical point is approached along the small--large black hole coexistence line. The black hole charge and the particle's total angular momentum are fixed, and the same spin $s$ in both phases is adopted. We define $\epsilon=1-T_{\rm coex}(p)/T_c$ and $x_{\rm S,L}=r_+^{\rm S,L}/Q$, where $\mathrm{S}$ and $\mathrm{L}$ denote the SBH and LBH, respectively. As shown in appendix~\ref{appB}, the coexistence conditions give

\begin{equation}
x_{\rm L}-x_{\rm S}
=4\sqrt{3}\,\epsilon^{1/2}+O(\epsilon^{3/2})
\label{eq:coexistence}
\end{equation}

\noindent as $\epsilon\to0^+$. Thus, the difference between the reduced horizon radii of the two coexisting phases vanishes as the square root of the reduced temperature deviation. For a smooth and nondegenerate branch of unstable circular orbits, we define the derivative of the dimensionless LE at the critical point by

\begin{equation}
B_c(s)=
\left.
\left(\frac{\partial\bar\lambda}{\partial x_+}\right)_{p,s,j,Q}
\right|_{x_+=\sqrt{6},\,p=1}.
\label{background}
\end{equation}

\noindent The black hole mass is varied with the horizon condition, and the circular orbit is recomputed on each background. At a given coexistence pressure, we expand
$\bar\lambda(x_+,p;s)$ in $x_+$ about the midpoint $x_m=(x_{\rm S}+x_{\rm L})/2$. The even-order terms in the displacement from the midpoint cancel in the phase difference. Since both the midpoint displacement from $\sqrt{6}$ and the pressure deviation from $p=1$ are $O(\epsilon)$, the linear term gives

\begin{align}
\Delta_{\bar\lambda}(\epsilon,s)=-B_c(s)(x_{\rm L}-x_{\rm S})+O(\epsilon^{3/2})
=A(s)\epsilon^{1/2}+O(\epsilon^{3/2}).
\label{critical_lyapunov}
\end{align}

\noindent Here $A(s)=-4\sqrt{3}\,B_c(s)$, and $\Delta_{\bar\lambda}(\epsilon,s)$ denotes the LE difference parametrized by $\epsilon$ along the coexistence line. For all five spins considered, the curves in panel~(a) are nearly parallel to the reference line of slope $1/2$, consistent with the critical exponent predicted by Eq.~\eqref{critical_lyapunov} for nonzero $B_c(s)$. The small vertical offsets visible in the inset reflect the spin dependence of the leading amplitude.

Panel~(b) compares the amplitude $A(s)$ obtained by extrapolating $\Delta_{\bar\lambda}(\epsilon,s)/\sqrt{\epsilon}$ to $\epsilon=0$ along the coexistence line with that calculated from $A(s)=-4\sqrt{3}\,B_c(s)$. The two determinations agree within the resolution of the plot. Over $-0.05\leq s\leq 0.05$, $A(s)$ increases approximately linearly from $0.2089$ to $0.2107$. The positivity of $A(s)$ implies that sufficiently close to the critical point, the selected orbit has a larger radial instability rate on the SBH background than on the LBH background. Eq.~\eqref{critical_lyapunov} also implies that \(\mathcal{E}(p,s)\to A(s)/A(0)\) as the critical point is approached. Thus, the fractional change in the exponent difference relative to the spinless case generally remains nonzero even though the difference itself vanishes. The derivative of $A(s)$ with respect to spin at $s=0$ determines the leading critical behaviour of the difference between the linear spin responses introduced in Figure~\ref{fig4}. Differentiating Eq.~\eqref{critical_lyapunov} at fixed coexistence pressure gives

\begin{equation}
\lim_{\epsilon\to0^+}\frac{\delta\chi_s(p)}{\sqrt{\epsilon}}=A'(0)=-4\sqrt{3}\,B_c'(0).
\label{spin_r}
\end{equation}

\noindent Combining Eqs.~\eqref{critical_lyapunov} and~\eqref{spin_r}, we obtain \(\delta\chi_s(p)/\Delta_{\bar\lambda}(p,0)\to A'(0)/A(0)\) as \(p\to1^-\).

Panel~(c) shows the ratio of the dimensionless LE difference $\Delta_{\bar\lambda}$ to the reduced latent heat $\bar{L}_{\rm lat}=L_{\rm lat}/Q$, where $L_{\rm lat}=T_{\rm coex}(S_{\rm LBH}-S_{\rm SBH})$ is the latent heat~\cite{SWWL2015,Mann2025}. Using $S_{\rm BH}=\pi r_+^2$, $QT_c=\sqrt{6}/(18\pi)$ and $x_{\rm L}+x_{\rm S}=2\sqrt{6}+O(\epsilon)$, we find

\begin{align}
\bar{L}_{\rm lat}=\pi Q T_{\rm coex}(x_{\rm L}+x_{\rm S})(x_{\rm L}-x_{\rm S})
=\frac{8\sqrt{3}}{3}\epsilon^{1/2}+O(\epsilon^{3/2}).
\label{latent_heat}
\end{align}

\noindent Since both $\Delta_{\bar\lambda}$ and $\bar{L}_{\rm lat}$ are proportional at leading order to the difference between the reduced horizon radii $x_{\rm L}-x_{\rm S}$, their ratio approaches a finite limit along the coexistence line,

\begin{equation}
\lim_{\epsilon\to0^+}\frac{\Delta_{\bar\lambda}(\epsilon,s)}{\bar{L}_{\rm lat}}
=-\frac{3}{2}B_c(s)=\frac{\sqrt{3}}{8}A(s).
\label{latent_heat_ratio}
\end{equation}

\noindent For each fixed spin, the ratio $\Delta_{\bar\lambda}/\bar{L}_{\rm lat}$ in panel~(c) varies only weakly with the temperature in the plotted range and approaches a finite positive value as $T_{\rm coex}/T_c\to1^-$. The limiting value increases with the spin, consistent with its proportionality to $A(s)$ in Eq.~\eqref{latent_heat_ratio}. For example, the spinless amplitude $A(0)\simeq0.2098$ gives a limiting ratio of approximately $0.04542$, in agreement with the spinless curve. Both the LE difference and the latent heat inherit the square-root scaling of $x_{\rm L}-x_{\rm S}$. The derivative $B_c(s)$ determines both the amplitude $A(s)$ and the limiting ratio.

\begin{figure*}[htbp]
	\centering
	\subcaptionbox{$s=-0.05$}{\includegraphics[width=0.42\textwidth]{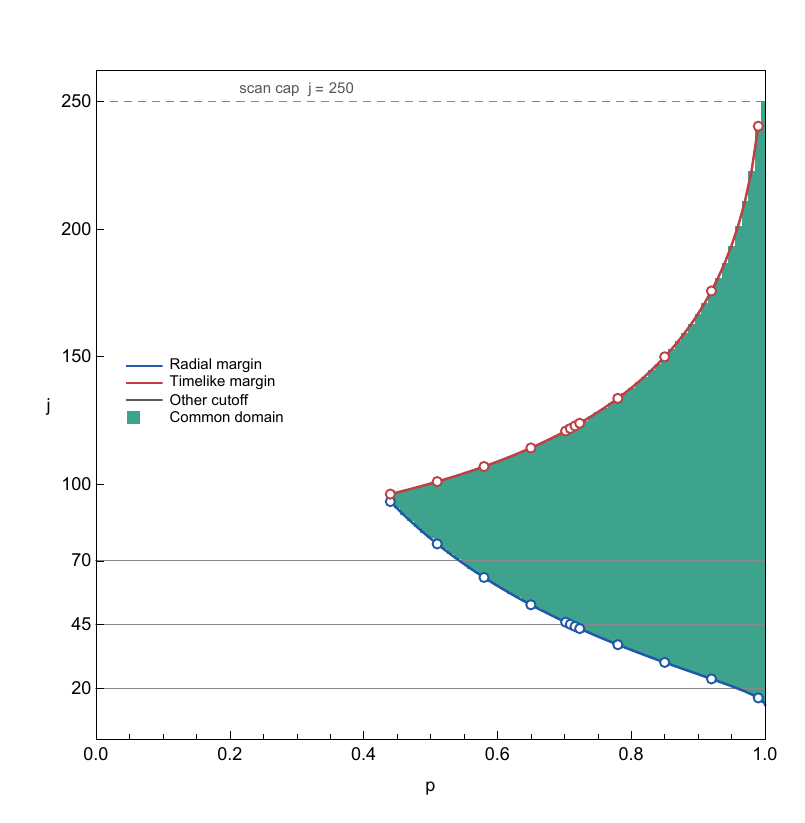}}
	\subcaptionbox{$s=0.00$}{\includegraphics[width=0.42\textwidth]{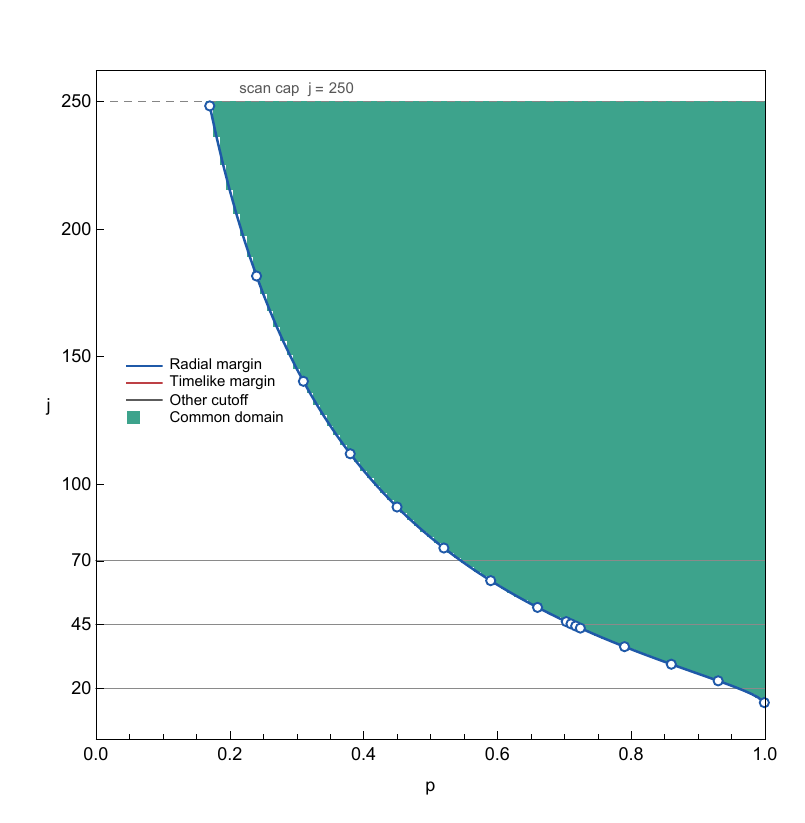}}\\[5mm]
	\subcaptionbox{$s=+0.05$}{\includegraphics[width=0.42\textwidth]{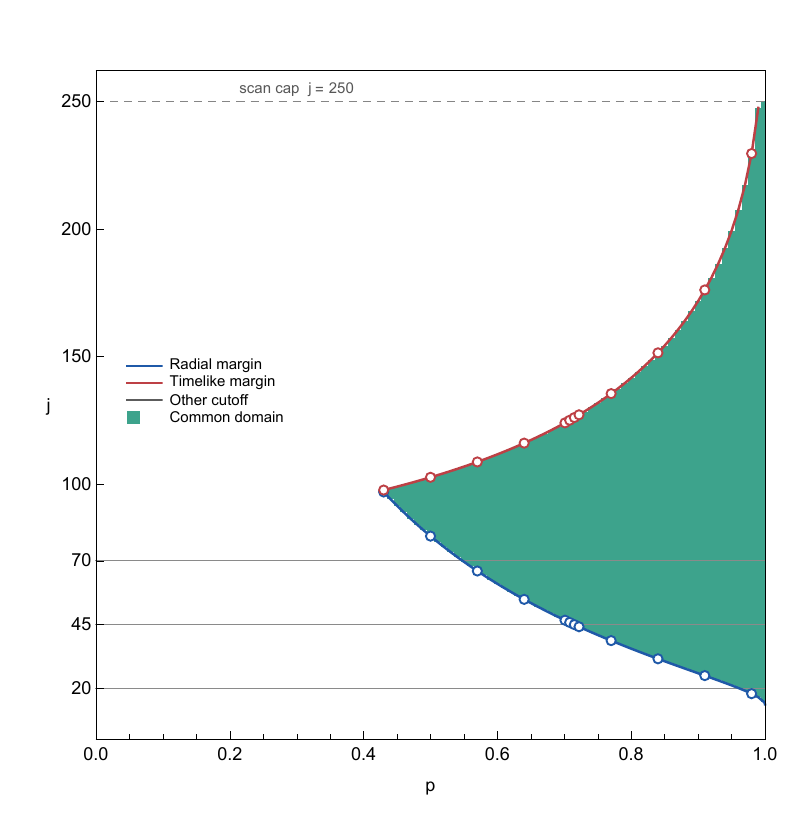}}
	\subcaptionbox{$j=45.00$}{\includegraphics[width=0.42\textwidth]{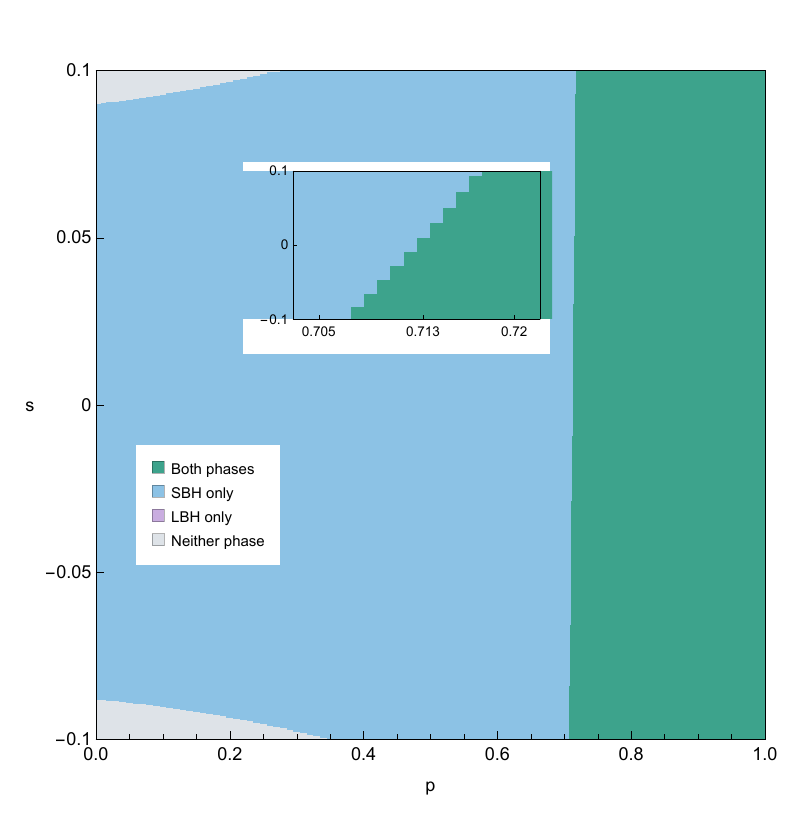}}
\caption{Domains of admissible unstable circular orbits along the small--large black hole coexistence line. (a)--(c) Common orbital domain (green) in the $(p,j)$ plane for $s=-0.05$, $0.00$ and $+0.05$, respectively. Blue curves mark the radial marginal-stability boundary of the LBH, and red curves mark the timelike limit of the SBH. The dashed line at $j=250.00$ indicates the scan limit. (d) Orbital availability in the $(p,s)$ plane at fixed $j=45.00$. The inset enlarges the boundary between the region where both phases admit an orbit and the region where only the SBH does.}
\label{fig6}
\end{figure*}

We finally determine the domain in which the LE difference $\Delta_{\bar\lambda}$ can be evaluated. For a given coexistence pressure and spin, let $\mathcal J_i(p,s)$ denote the set of total angular momenta for which the unstable circular-orbit branch considered here satisfies the admissibility conditions in phase $i\in\{\mathrm{SBH},\mathrm{LBH}\}$. The common domain is

\begin{equation}
\mathcal J_{\rm common}(p,s)
=\mathcal J_{\rm SBH}(p,s)\cap\mathcal J_{\rm LBH}(p,s),
\qquad 0<p<1.
\label{eq:common_orbit_domain}
\end{equation}

\noindent When each phase admits a single interval $(j_{-,i},j_{+,i})$, the common interval is nonempty if $\max_i j_{-,i}<\min_i j_{+,i}$.

Panels~(a)--(c) of figure~\ref{fig6} show the common domain in the $(p,j)$ plane for $s=-0.05$, $0$ and $+0.05$, respectively. In all three panels, the lower bound on $j$ decreases with increasing the pressure wherever the common domain exists. The blue curves mark the radial marginal-stability boundary of circular orbits in the LBH spacetime, where $P(r_0)=P'(r_0)=P''(r_0)=0$ and $\bar\lambda^2=0$. Using the TD momentum--velocity relation in
appendix~\ref{app:lE}, we obtain the coordinate angular velocity of a circular orbit,

\begin{equation}
\Omega_0
=\left.\frac{u^\phi}{u^t}\right|_{r=r_0}
=\left.
\frac{f\mathcal N_\phi}{r^2\mathcal N_t}
\frac{1-S^2f''/2}{\mathcal C}
\right|_{r=r_0}.
\label{eq:angular_velocity}
\end{equation}

\noindent The norm of the four-velocity can then be written as

\begin{equation}
g_{\mu\nu}u^\mu u^\nu=-(u^t)^2\mathcal{T},
\qquad
\mathcal{T}\equiv f(r_0)-x_0^2\widehat{\Omega}_0^2,
\label{eq:timelike}
\end{equation}

\noindent where $x_0=r_0/Q$ and $\widehat{\Omega}_0=Q\Omega_0$. Timelike circular motion
requires $\mathcal{T}>0$. In the finite-spin panels, the red curves mark the limit $\mathcal{T}=0$ on the SBH, where the circular-orbit conditions Eq.~\eqref{eq:P_circular} still hold. For $s=0$, exterior circular geodesics satisfy $\mathcal T=f(r_0)/(1+j^2/x_0^2)>0$ at finite $j$. The common domain in panel~(b) therefore extends to the scan limit $j=250$. The two boundaries can exclude a common interval even when the black hole phases coexist. At $p=0.40$, for example, the LBH radial threshold lies above the SBH  timelike limit for both finite spins. At $p=0.80$, the corresponding kinematic intervals are approximately $35.07<j<137.64$ for $s=-0.05$ and $35.58<j<141.61$ for $s=+0.05$. The timelike limit gives a kinematic upper bound.

Figure~\ref{fig6}(d) shows the $(p,s)$ section at fixed $j=45.00$. As the coexistence pressure is lowered to the boundary magnified in the inset, the LBH orbit reaches radial marginal stability, while the SBH still admits an unstable circular orbit. The threshold pressures are approximately $0.70986$, $0.71248$ and $0.71497$ for $s=-0.05$, $0$ and $+0.05$, respectively. Increasing the spin thus slightly raises the minimum coexistence pressure required for both phases to admit the selected orbit. At lower pressures and near the ends of the plotted
spin range, the SBH orbit also ceases to satisfy the timelike condition, giving rise to the grey regions in which neither phase admits an admissible unstable circular orbit on the selected branch. The common orbital domain identified here is kinematic and remains subject to the validity of the pole–dipole approximation.

\section{Conclusions and discussion}
\label{sec4}

We have investigated the small--large black hole transition in RN--AdS spacetime using the radial LE of unstable circular orbits of spinning test particles. For the same dimensionless  angular momentum $j$ and spin $s$, the radial instability rates can differ between the two coexisting phases. The particle spin modifies this difference without affecting the coexistence temperature. At a given coexistence pressure, varying the spin changes the radius, conserved energy and radial instability rate of the selected orbit. The unequal responses of the two phases give rise to the spin dependence of the LE difference. Near zero spin, the magnitude of the linear spin response is larger in the LBH phase throughout the coexistence interval considered, and the difference between the two responses vanishes as the critical point is approached.

As the critical point is approached along the coexistence line, the LE difference vanishes with a critical exponent of $1/2$ for all spins considered, but with a spin-dependent amplitude. For a smooth and nondegenerate orbit branch with $B_c(s)\ne0$, this behaviour follows from the square-root scaling of the horizon-radius difference $x_{\rm L}-x_{\rm S}$. The critical amplitudes obtained by extrapolation along the coexistence line agree with
those calculated from the relation $A(s)=-4\sqrt{3}\,B_c(s)$, where $B_c(s)$ is the derivative
of the dimensionless LE with respect to the dimensionless horizon radius, evaluated along the selected orbit branch at the critical point. The derivative $A'(0)$ further determines the leading critical behaviour of the difference between the linear spin responses of the two phases. The reduced latent heat exhibits the same square-root scaling, and its ratio with the LE difference is governed by the same derivative $B_c(s)$, with $\Delta_{\bar\lambda}/\bar{L}_{\rm lat}$ approaching a finite, spin-dependent limit at the critical point.

Within the parameter range considered, radial marginal stability of circular orbits in the LBH spacetime sets the lower bound on $j$ wherever the common domain exists. For the nonzero spins considered, the timelike condition in the SBH spacetime can also impose an upper bound on $j$. Thermodynamic coexistence alone does not guarantee the existence of admissible unstable circular orbits
in both phases. The LE difference is therefore defined only within the common orbital domain. Extending the analysis to other angular momenta and orbit branches would help clarify its dependence on the choice of probe.

\appendix
\section{Radial velocity and equivalence of two methods for calculating the LE}
\label{app:lE}

We derive the radial velocity used in Section~\ref{sec2} and show that the effective-potential method gives the same coordinate-time LE as the radial linearization.

Differentiating the TDSSC \eqref{eq:tdssc} along the worldline and using the MPD equations \eqref{MPD1} and \eqref{MPD2} with $p_\mu p^\mu=-1$, we obtain

\begin{align}
&(\delta^\mu{}_\rho-\mathcal B^\mu{}_\rho)u^\rho=-(p_\nu u^\nu)p^\mu,
\label{eq:velocity_constraint_linear}\\
&\mathcal B^\mu{}_\rho=\frac12 S^{\mu\nu}R_{\nu\rho\alpha\beta}S^{\alpha\beta}.
\label{eq:B_linear}
\end{align}

\noindent When $I-\mathcal B$ is invertible, we define $v^\mu=[(I-\mathcal B)^{-1}]^\mu{}_\nu p^\nu$. On the future-directed timelike branch, the proper-time normalization then gives $u^\mu=\frac{v^\mu}{\sqrt{-g_{\alpha\beta}v^\alpha v^\beta}}$. The normalization factor cancels in the ratio

\begin{equation}
\frac{dr}{dt}=\frac{u^r}{u^t}=\frac{v^r}{v^t}.
\label{eq:radial_velocity_linear}
\end{equation}

In the static region outside the event horizon, let $(0)$, $(1)$ and $(3)$ denote the time, radial and azimuthal directions of the static orthonormal frame. The relevant curvature components obey

\begin{equation}
R_{(0)(3)(0)(3)}
=-R_{(1)(3)(1)(3)}=\frac{f'}{2r},
\qquad
R_{(0)(3)(1)(3)}=0.
\end{equation}

\noindent These relations are preserved under a radial Lorentz boost. We choose the boost so that $p^{(1')}=0$. In this frame, the equatorial restriction and the TDSSC imply $S^{(0')(3)}=0$. The only independent spin components are therefore $S^{(0')(1')}$ and $S^{(1')(3)}$. The curvature block on the bivectors $(0'1')$, $(0'3)$ and $(1'3)$ is diagonal. Substituting these properties into \eqref{eq:B_linear} gives $\mathcal B^{(1')}{}_{(0')}=\mathcal B^{(1')}{}_{(3)}=0$. Equatorial reflection symmetry also gives
$\mathcal B^{(1')}{}_{(2)}=0$, where $(2)$ is the polar direction. The radial row of $(I-\mathcal B)v=p$ thus reduces to

\begin{equation}
\bigl(1-\mathcal B^{(1')}{}_{(1')}\bigr)v^{(1')}=0.
\end{equation}

\noindent Invertibility of $I-\mathcal B$ implies $v^{(1')}=0$. Consequently, the time--radial projections of $v^\mu$ and $p^\mu$ are proportional in both the boosted and static frames. Using \eqref{eq:radial_velocity_linear}, we obtain

\begin{equation}
\frac{dr}{dt}=\frac{p^r}{p^t}
=\frac{f^2(r)}{-p_t(r)}p_r=H(r)p_r,
\label{eq:rnads_radial_velocity}
\end{equation}

\noindent where $H(r)$ is defined in Eq.~\eqref{eq:Hg}.

The effective-potential method has been used to calculate the radial LE of spinning particles
\cite{JLLL,CYL2026}. On the mass shell $p_r^2=P(r)$, the radial equation takes the form

\begin{equation}
\frac12\dot r^{\,2}+V_{\rm eff}(r)=0,
\qquad
V_{\rm eff}(r)=-\frac12 H^2(r)P(r),
\end{equation}

\noindent where a dot denotes differentiation with respect to the coordinate time. Using Eq.~\eqref{eq:reduce}, we obtain

\begin{equation}
\ddot r=\frac12(H^2P)'=-V_{\rm eff}'.
\end{equation}

\noindent The circular-orbit conditions \eqref{eq:P_circular} imply $V_{\rm eff}'(r_0)=0$. Linearizing the radial equation about $r=r_0$ gives $\delta\ddot r=-V_{\rm eff}''(r_0)\delta r$. For an unstable circular orbit, the positive growth rate is

\begin{equation}
\lambda_{\rm eff}
=\sqrt{-V_{\rm eff}''(r_0)}
=H(r_0)\sqrt{\frac{P''(r_0)}{2}}.
\label{eq:lEP}
\end{equation}

\noindent All radial derivatives are taken at fixed $E$, $J$, $S$, and black hole parameters. Equation~\eqref{eq:lEP} agrees with Eq.~\eqref{LE}, so that $\lambda_{\rm eff}=\lambda$, where $\lambda$ is the positive eigenvalue of the radial Jacobian in Eq.~\eqref{eq:JCB}.

\section{Near-critical expansion of the horizon radii along the coexistence line}
\label{appB}

The analytic coexistence curve of the four-dimensional RN--AdS black hole was obtained by Maxwell's equal-area construction~\cite{SS2013,LML2015}. Here we recover the same curve by equating the temperatures and Gibbs free energies of the two phases, and derive the near-critical expansions of the horizon radius separation and midpoint used in Eq.~\eqref{critical_lyapunov}.

At fixed black hole charge $Q$, we let $x_+=r_+/Q$. The temperature and Gibbs free energy of the RN--AdS black hole can be written as

\begin{equation}
4\pi Q T(x_+,p)=\frac{1}{x_+}-\frac{1}{x_+^3}+\frac{p}{12}x_+,
\quad
\frac{4G(x_+,p)}{Q}=x_++\frac{3}{x_+}-\frac{p}{36}x_+^3.
\end{equation}

\noindent For a coexistence pair $x_{\rm S}<x_{\rm L}$, we set $v=x_{\rm S}x_{\rm L}$ and $w=x_{\rm S}+x_{\rm L}$. Equating the temperatures and Gibbs free energies of the two phases and dividing each difference by $x_{\rm L}-x_{\rm S}$ gives

\begin{equation}
-\frac{1}{v}+\frac{w^2-v}{v^3}+\frac{p}{12}=0,
\quad
1-\frac{3}{v}-\frac{p}{36}(w^2-v)=0.
\end{equation}

\noindent Eliminating $w^2-v$ yields

\begin{equation}
(pv^2-36)(pv^2-12v+36)=0.
\end{equation}

\noindent The second factor gives $w^2=4v$ upon substitution into the temperature equation, corresponding to coincident radii. For the distinct coexistence radii, the positive solution is
$v=6/\sqrt p$. The sum and difference then satisfy

\begin{equation}
w^2=\frac{12(3-\sqrt p)}{p},
\quad
x_{\rm L}-x_{\rm S}=6\sqrt{\frac{1-\sqrt p}{p}}.
\end{equation}

\noindent Substitution of either coexistence radius into the temperature gives

\begin{equation}
\frac{T_{\rm coex}}{T_c}=\sqrt{\frac{p(3-\sqrt p)}{2}}.
\end{equation}

\noindent Expanding about $p=1$ gives

\begin{equation}
\epsilon=\frac{3}{8}(1-p)+O((1-p)^2),
\quad
(x_{\rm L}-x_{\rm S})^2=18(1-p)+O((1-p)^2).
\end{equation}

\noindent Consequently,

\begin{equation}
x_{\rm L}-x_{\rm S}=4\sqrt{3}\,\epsilon^{1/2}+O(\epsilon^{3/2}),
\quad
\frac{x_{\rm L}+x_{\rm S}}{2}=\sqrt{6}+O(\epsilon).
\end{equation}

\noindent These expansions are independent of the particle spin in the test-particle approximation. In Eq.~\eqref{critical_lyapunov}, the horizon radius separation sets the square-root scale, while the response of the selected orbit, encoded in $B_c(s)$, sets the spin-dependent amplitude.


\begin{thebibliography}{99}
	
\small
	
\bibitem{HawkingPage1983}
S.W. Hawking and D.N. Page,
\emph{Thermodynamics of black holes in anti-de Sitter space},
\emph{Commun. Math. Phys.} \textbf{87} (1983) 577.
	
\bibitem{Chamblin1999}
A. Chamblin, R. Emparan, C.V. Johnson and R.C. Myers,
\emph{Charged AdS black holes and catastrophic holography},
\emph{Phys. Rev. D} \textbf{60} (1999) 064018.
	
\bibitem{KRT2009}
D. Kastor, S. Ray and J. Traschen,
\emph{Enthalpy and the mechanics of AdS black holes},
\emph{Class. Quantum Grav.} \textbf{26} (2009) 195011.
	
\bibitem{Dolan2011}
B.P. Dolan,
\emph{The cosmological constant and the black hole equation of state},
\emph{Class. Quantum Grav.} \textbf{28} (2011) 125020.
	
\bibitem{KM2012}
D. Kubiz\v{n}\'ak and R.B. Mann,
\emph{$P$-$V$ criticality of charged AdS black holes},
\emph{JHEP} \textbf{07} (2012) 033.

\bibitem{Altamirano2013}
N. Altamirano, D. Kubiz\v{n}\'ak and R.B. Mann,
\emph{Reentrant phase transitions in rotating anti-de Sitter black holes},
\emph{Phys. Rev. D} \textbf{88} (2013) 101502.
	
\bibitem{HBBM2015}
R.A. Hennigar, W.G. Brenna and R.B. Mann,
\emph{$P$-$v$ criticality in quasitopological gravity},
\emph{JHEP} \textbf{07} (2015) 077.
	
\bibitem{Frassino2014}
A.M. Frassino, D. Kubiz\v{n}\'ak, R.B. Mann and F. Simovic,
\emph{Multiple reentrant phase transitions and triple points in Lovelock thermodynamics},
\emph{JHEP} \textbf{09} (2014) 080.
	
\bibitem{Altamirano2014}
N. Altamirano, D. Kubiz\v{n}\'ak, R.B. Mann and Z. Sherkatghanad,
\emph{Kerr-AdS analogue of triple point and solid/liquid/gas phase transition},
\emph{Class. Quantum Grav.} \textbf{31} (2014) 042001.
	
\bibitem{WeiLiu2014}
S.W. Wei and Y.X. Liu,
\emph{Triple points and phase diagrams in the extended phase space of charged Gauss-Bonnet black holes in AdS space},
\emph{Phys. Rev. D} \textbf{90} (2014) 044057.
	
\bibitem{Cai2021}
R.G. Cai,
\emph{Oscillatory behaviors near a black hole triple point},
\emph{Sci. China Phys. Mech. Astron.} \textbf{64} (2021) 290432.
	
\bibitem{Tavakoli2022}
M. Tavakoli, J. Wu and R.B. Mann,
\emph{Multi-critical points in black hole phase transitions},
\emph{JHEP} \textbf{12} (2022) 117 [Erratum: \emph{JHEP} \textbf{12} (2023) 012].
	
\bibitem{WuMann2023}
J. Wu and R.B. Mann,
\emph{Multicritical phase transitions in multiply rotating black holes},
\emph{Class. Quantum Grav.} \textbf{40} (2023) 06LT01.
	
\bibitem{WuMannLovelock2023}
J. Wu and R.B. Mann,
\emph{Multicritical phase transitions in Lovelock AdS black holes},
\emph{Phys. Rev. D} \textbf{107} (2023) 084035.
	
\bibitem{HMT2017}
R.A. Hennigar, R.B. Mann and E. Tjoa,
\emph{Superfluid black holes},
\emph{Phys. Rev. Lett.} \textbf{118} (2017) 021301.
	
\bibitem{WeiLiu2015}
S.W. Wei and Y.X. Liu,
\emph{Insight into the microscopic structure of an AdS black hole from a thermodynamical phase transition},
\emph{Phys. Rev. Lett.} \textbf{115} (2015) 111302
[Erratum: \emph{Phys. Rev. Lett.} \textbf{116} (2016) 169903].
	
\bibitem{WeiLiuMann2019}
S.W. Wei, Y.X. Liu and R.B. Mann,
\emph{Repulsive interactions and universal properties of charged anti-de Sitter black hole microstructures},
\emph{Phys. Rev. Lett.} \textbf{123} (2019) 071103.
	
\bibitem{CCLY2013}
R.G. Cai, L.M. Cao, L. Li and R.Q. Yang,
\emph{$P$-$V$ criticality in the extended phase space of Gauss-Bonnet black holes in AdS space},
\emph{JHEP} \textbf{09} (2013) 005.
	
\bibitem{XCH2015}
J.F. Xu, L.M. Cao and Y.P. Hu,
\emph{$P$-$V$ criticality in the extended phase space of black holes in massive gravity},
\emph{Phys. Rev. D} \textbf{91} (2015) 124033.
	
\bibitem{GWWY2022}
G.Z. Guo, P. Wang, H.W. Wu and H.T. Yang,
\emph{Thermodynamics and phase structure of an Einstein-Maxwell-scalar model in extended phase space},
\emph{Phys. Rev. D} \textbf{105} (2022) 064069.
	
\bibitem{Singh2020}
D.V. Singh and S. Siwach,
\emph{Thermodynamics and P-v criticality of Bardeen-AdS black hole in 4D Einstein-Gauss-Bonnet gravity},
\emph{Phys. Lett. B} \textbf{808} (2020) 135658.
	
\bibitem{ZHJL2019}
M. Zhang, S.Z. Han, J. Jiang and W.B. Liu,
\emph{Circular orbit of a test particle and phase transition of a black hole},
\emph{Phys. Rev. D} \textbf{99} (2019) 065016.

\bibitem{ZLY2017}
D.C. Zou, Y. Liu and R. Yue,
\emph{Behavior of quasinormal modes and Van der Waals-like phase transition of charged AdS black holes in massive gravity},
\emph{Eur. Phys. J. C} \textbf{77} (2017) 365.

\bibitem{LML2021}
S.Q. Lan, J.X. Mo, G.Q. Li and X.B. Xu,
\emph{Effects of dark energy on dynamic phase transition of charged AdS black holes},
\emph{Phys. Rev. D} \textbf{104} (2021) 104032.

\bibitem{DLZ2022}
Y.Z. Du, H.F. Li and L.C. Zhang,
\emph{Continuous phase transition of higher-dimensional de-Sitter spacetime with non-linear source},
\emph{Eur. Phys. J. C} \textbf{82} (2022) 370.
		
\bibitem{WLW2019}
S.W. Wei, Y.X. Liu and Y.Q. Wang,
\emph{Probing the relationship between the null geodesics and thermodynamic phase transition for rotating Kerr-AdS black holes},
\emph{Phys. Rev. D} \textbf{99} (2019) 044013.
	
\bibitem{XWLW2019}
Y.M. Xu, H.M. Wang, Y.X. Liu and S.W. Wei,
\emph{Photon sphere and reentrant phase transition of charged Born-Infeld-AdS black holes},
\emph{Phys. Rev. D} \textbf{100} (2019) 104044.
	
\bibitem{KRPAA2020}
A. Naveena Kumara, C.L. Ahmed Rizwan, S. Punacha, K.M. Ajith and M.S. Ali,
\emph{Photon orbits and thermodynamic phase transition of regular AdS black holes},
\emph{Phys. Rev. D} \textbf{102} (2020) 084059.
	
\bibitem{Zhao2026}
Z.Q. Zhao, Z.Y. Nie, S.W. Wei, J.F. Zhang and X. Zhang,
\emph{Interior geometry of black holes as a probe of first-order phase transition},
\emph{Eur. Phys. J. C} \textbf{86} (2026) 937.
	
\bibitem{Zhang2026}
S.H. Zhang, Z.Q. Zhao, Z.Y. Li, J.F. Zhang and X. Zhang,
\emph{Gaussian curvature and Lyapunov exponent as probes of black hole phase transitions},
\emph{Phys. Lett. B} \textbf{880} (2026) 140811.
	
\bibitem{Guo2022}
X. Guo, Y. Lu, B. Mu and P. Wang,
\emph{Probing phase structure of black holes with Lyapunov exponents},
\emph{JHEP} \textbf{08} (2022) 153.
	
\bibitem{Yang2023}
S.J. Yang, J. Tao, B.R. Mu and A. He,
\emph{Lyapunov exponents and phase transitions of Born-Infeld AdS black holes},
\emph{JCAP} \textbf{07} (2023) 045.
	
\bibitem{LTW2023}
X. Lyu, J. Tao and P. Wang, 
\emph{Probing the thermodynamics of charged Gauss Bonnet AdS black holes with the Lyapunov exponent},
\emph{Eur. Phys. J. C} \textbf{84} (2024) 974.
	
\bibitem{Gogoi2024}
N.J. Gogoi, S. Acharjee and P. Phukon,
\emph{Lyapunov exponents and phase transition of Hayward AdS black hole},
\emph{Eur. Phys. J. C} \textbf{84} (2024) 1144.
	
\bibitem{Shukla2024}
B. Shukla, P.P. Das, D. Dudal and S. Mahapatra,
\emph{Interplay between the Lyapunov exponents and phase transitions of charged AdS black holes},
\emph{Phys. Rev. D} \textbf{110} (2024) 024068.
	
\bibitem{Kumara2024}
A. Naveena Kumara, S. Punacha and M.S. Ali,
\emph{Lyapunov exponents and phase structure of Lifshitz and hyperscaling violating black holes},
\emph{JCAP} \textbf{07} (2024) 061.
	
\bibitem{Chen2025}
D.Y. Chen, C. Yang and Y.T. Liu,
\emph{Lyapunov exponents as probes for a phase transition of a Kerr-AdS black hole},
\emph{Phys. Lett. B} \textbf{865} (2025) 139463.
	
\bibitem{DLMG2025}
Y.Z. Du, H.F. Li, Y.B. Ma and Q. Gu,
\emph{Phase structure of the de Sitter Spacetime with KR field based on the Lyapunov exponent},
\emph{Eur. Phys. J. C} \textbf{85} (2025) 78.
	 
\bibitem{KM2015}
D. Kubiz\v{n}\'ak and R.B. Mann,
\emph{Black hole chemistry},
\emph{Can. J. Phys.} \textbf{93} (2015) 999.
	
\bibitem{KMT2017}
D. Kubiz\v{n}\'ak, R.B. Mann and M. Teo,
\emph{Black hole chemistry: thermodynamics with Lambda},
\emph{Class. Quantum Grav.} \textbf{34} (2017) 063001.
	
\bibitem{NTW2012}
C. Niu, Y. Tian and X.N. Wu,
\emph{Critical phenomena and thermodynamic geometry of RN-AdS black holes},
\emph{Phys. Rev. D} \textbf{85} (2012) 024017.

\bibitem{Gunasekaran2012}
S. Gunasekaran, D. Kubiz\v{n}\'ak and R.B. Mann,
\emph{Extended phase space thermodynamics for charged and rotating black holes and Born-Infeld vacuum polarization},
\emph{JHEP} \textbf{11} (2012) 110.
	
\bibitem{HH}
R. Hojman and S. Hojman, 
\emph{Spinning charged test particles in a Kerr–Newman background}, 
\emph{Phys. Rev. D} \textbf{15} (1977) 2724.
	
\bibitem{WT1}
W. Tulczyjew, 
\emph{Motion of multipole particles in general relativity theory}, 
\emph{Acta Physica Polonica} \textbf{18} (1959) 393.
	
\bibitem{WT2}
A.J. Hanson and T. Regge, 
\emph{The relativistic spherical top}, 
\emph{Ann. Phys.} \textbf{87} (1974) 498.

\bibitem{Cardoso2009}
V. Cardoso, A.S. Miranda, E. Berti, H. Witek and V.T. Zanchin,
\emph{Geodesic stability, Lyapunov exponents, and quasinormal modes},
\emph{Phys. Rev. D} \textbf{79} (2009) 064016.

\bibitem{LG2022}
Y.Q. Lei and X.H. Ge,
\emph{Circular motion of charged particles near	a charged black hole},
\emph{Phys. Rev. D} \textbf{105} (2022) 084011.

\bibitem{SWWL2015}
S.W. Wei and Y.X. Liu,
\emph{Clapeyron equations and fitting formula of the coexistence curve in the extended phase space of charged AdS black holes},
\emph{Phys. Rev. D} \textbf{91} (2015) 044018.

\bibitem{Mann2025}
R.B. Mann,
\emph{Black hole chemistry: The first 15 years},
\emph{Int. J. Mod. Phys. D}  \textbf{34} (2025) 2542001.
	
\bibitem{JLLL}
S. Jeong, B.H. Lee, H. Lee and W. Lee, 
\emph{Homoclinic orbit and the violation of the chaos bound around a black hole with anisotropic matter fields}, 
\emph{Phys. Rev. D} \textbf{107} (2023) 104037.

\bibitem{CYL2026}
D.Y. Chen, C. Yang and K.Q. Liu,
\emph{Chaos bound for spinning particles in	Kerr--Newman--AdS black holes},
\emph{JHEP} \textbf{10} (2026) 254.

	
\bibitem{SS2013}
E. Spallucci and A. Smailagic,
\emph{Maxwell's equal-area law for charged Anti-de Sitter black holes},
\emph{Phys. Lett. B} \textbf{723} (2013) 436.

\bibitem{LML2015}
S.Q. Lan, J.X. Mo and W.B. Liu, 
\emph{A note on Maxwell’s equal area law for black hole phase transition}, 
\emph{Eur. Phys. J. C} \textbf{75} (2015) 419.
	







\end{thebibliography}
\end{document}